\documentclass[prb,aps,superscriptaddress,twocolumn,floatfix]{revtex4-2}
\usepackage{amsmath,amssymb}
\usepackage{graphicx}
\usepackage{dcolumn}
\usepackage[utf8]{inputenc}
\usepackage{multirow}
\usepackage{bm}
\usepackage[english]{babel}
\usepackage{adjustbox}
\usepackage{booktabs}
\usepackage{tabularx}
\usepackage{xcolor}
\definecolor{BLUE}{named}{blue}
\definecolor{BLUE}{named}{blue}
\usepackage{array}
\usepackage{booktabs}
\usepackage{multirow}
\usepackage[table]{xcolor}

\definecolor{lightblue}{HTML}{E6F2FF}
\definecolor{lightorange}{HTML}{FFF0E6}

\newcolumntype{R}[1]{>{\raggedleft\let\newline\\\arraybackslash\hspace{0pt}}m{#1}}

\usepackage{hyperref} 
\usepackage{cleveref} 
\definecolor{lifnew}{HTML}{007F99}

\begin{document}

\title{Low-rank tensor decomposition of the electron-phonon vertex in the Wannier representation}

\author{Davide Patricelli}
\affiliation{University of Vienna, Faculty of Physics, Vienna, Austria}

\author{Samuel Recker}
\affiliation{University of Vienna, Faculty of Physics, Vienna, Austria}

\author{Cesare Franchini}
\affiliation{University of Vienna, Faculty of Physics, Vienna, Austria}
\affiliation{Dipartimento di Fisica e Astronomia, Universit\`{a} di Bologna, 40127 Bologna, Italy}
\date{\today}

\begin{abstract}
First-principles calculations of electron--phonon interactions rely on
interpolating the electron--phonon vertex from coarse to fine momentum
grids in the Wannier representation, a step whose memory and cost limit
the calculation of transport, superconductivity and polarons. In this
representation the vertex has an intrinsic low-rank structure, rooted in
the localization of the Wannier functions and of the deformation
potential, which allows it to be compressed and its interpolation to be
accelerated.
Existing schemes based on the singular value decomposition
(SVD) exploit this structure separately for each triplet of orbitals and
atomic displacement, treating the tensor as a collection of independent
matrices. Here we introduce a tensor representation in real space, based
on the Tucker decomposition, in which a single pair of lattice-vector
bases is shared by all orbitals and displacements and the coupling is
carried by a small core tensor. The factorization is deterministic, has
an exactly known reconstruction error, and replaces the vertex in
standard interpolation workflows without further changes. For silicon,
lead and magnesium diboride, at fixed reconstruction error it requires
2--7 times less memory and, for momenta evaluated on demand, interpolates
1.6--3.6 times faster than the SVD, with comparable accuracy for the
superconducting properties and a lower one for the hole mobility of
silicon; at equal cost, it is equally or more accurate for all the
observables considered. In a diagrammatic Monte Carlo calculation of the
electron polaron in LiF, at fixed reconstruction error the Tucker
representation increases the on-demand sampling rate by a factor of 3.3
over the SVD and uses a quarter of the memory for the short-range
factors, and both reproduce the polaron energy of the uncompressed
vertex within 1\%.
\end{abstract}
\maketitle

\section{Introduction}
Electron--phonon (\mbox{el-ph}) coupling is a fundamental interaction in materials, governing many physical properties at both zero and finite temperature, such as electrical conductivity~\cite{ziman1960electrons}, conventional superconductivity~\cite{schrieffer1983theory}, carrier mobility in semiconductors~\cite{giustino2017electron}, and polaron formation~\cite{alexandrov2010advances,Franchini2021,dai2025polarons}.   

In a many-body treatment, these quantities are determined by the \mbox{el-ph} matrix element~\cite{giustino2017electron}, the probability amplitude for the scattering of an electron from an initial state in band $n$ with momentum $\mathbf{k}$ to a final state in band $m$ with momentum $\mathbf{k}+\mathbf{q}$, through the absorption or emission of a phonon of branch $\nu$ and momentum
$\mathbf{q}$~\cite{luo2024data}:
\begin{equation}
\begin{split}
& g_{mn\nu}(\mathbf{k},\mathbf{q}) =
\langle m\mathbf{k}+\mathbf{q} \,|\, \partial_{\mathbf{q}\nu} V \,|\, n\mathbf{k} \rangle \\
& \; = \langle m\mathbf{k}+\mathbf{q} \,|\, \sqrt{\frac{\hbar}{2\omega_{\nu\mathbf{q}}}}\sum_{p\kappa\alpha}\frac{\mathbf{e}_{\nu\mathbf{q}}^{\kappa\alpha}}{\sqrt{M_\kappa}}\, e^{i\mathbf{q}\cdot\mathbf{R}_p}\,
\partial_{p\kappa\alpha} V \,|\, n\mathbf{k}\rangle ,
\end{split}
\label{eq:elph_tensor}
\end{equation}
where the second line expresses the perturbation potential, to first order in the atomic displacements, as the variation of the effective potential with respect to a phonon normal mode of frequency
$\omega_{\nu\mathbf{q}}$ and polarization $\mathbf{e}_{\nu\mathbf{q}}$, written in terms of the displacement along the Cartesian direction $\alpha$ of atom $\kappa$, of mass $M_\kappa$, in the unit cell at $\mathbf{R}_p$~\cite{baroni2001phonons,giustino2017electron,luo2024data}.

\textit{Ab initio} methods based on density functional theory (DFT) and on its extension to phonon perturbations, either through density functional perturbation theory (DFPT) in the unit cell or through finite differences in supercells~\cite{baroni2001phonons,Merkel_2025}, give access to these matrix elements from first principles. The calculation of observables, however, requires them on dense momentum grids for both electrons and phonons, which amounts to trillions of entries and tens to hundreds of terabytes of storage and cannot be obtained directly from DFPT.

Interpolation schemes based on the spatial localization of the electronic Wannier functions and of the phonon perturbation solve this problem by generating the matrix elements on fine grids from a coarse-grid calculation~\cite{marzari2012maximally,giustino2007electron,Calandra2010}.
They are now available in several first-principles codes, such as \textsc{EPW}~\cite{ponce2016epw}, \textsc{PERTURBO}~\cite{Zhou2021perturbo}, \textsc{EPIq}~\cite{Marini2024epiq}, and \textsc{VASP}~\cite{PAW_el_ph}, while a related scheme implemented in \textsc{ABINIT}~\cite{Brunin2020} interpolates the scattering potentials in real space and computes the electronic wave functions explicitly on the dense grid. These schemes are complemented by analytic corrections that account for finite-supercell effects and for the long-range electrostatic contributions in polar materials~\cite{Polar,Polar2,Polar3}.

The same localization gives the \mbox{el-ph} matrix elements in the Wannier basis an intrinsic low-rank structure~\cite{luo2024data}. This enables a compressed representation by means of the singular value decomposition (SVD)~\cite{luo2024data}, with direct benefits for the memory and the computational cost of the interpolation; other strategies to reduce the cost of el-ph calculations rely on improved interpolation and sampling schemes~\cite{Chaves2020,Deng2020} or on GPU implementations of the Wannier interpolation~\cite{Liu2026}. The SVD compression has also made it possible to combine \textit{ab initio} el-ph interactions with diagrammatic Monte
Carlo (DiagMC)~\cite{luo2025first}.

DiagMC provides numerically exact, nonperturbative solutions of el-ph models at all coupling strengths~\cite{HahnThesis}, such as the Fr\"ohlich model~\cite{Frohlich1954} for large polarons~\cite{Prokofev1998,DiagMC,Hahn2018}, whose parameters can also be obtained from first principles~\cite{deMelo2023froehlich,Vasilchenko2024froehlich,luo2025first}, the Holstein model for small polarons~\cite{RagniThesis}, and models with acoustic phonons~\cite{DiagMc2}, and has recently been extended to nonlinear el-ph interactions~\cite{PhysRevB.107.L121109,PhysRevB.110.075107,6127-phps,q5sl-wtlp,kluibenschedl2026firstprinciplestheoryphononrenormalization}, which are needed in
materials where strong polar coupling, anharmonicity, or large-amplitude soft phonon modes are important~\cite{PhysRevB.111.184320,jl6h-yzky}. Replacing the
model vertex with the \textit{ab initio} one requires a large number of matrix elements to be evaluated on demand along the Markov chain, at momenta that cannot be predicted in advance, so that the memory
footprint and the cost per matrix element of the compressed representation become the limiting factors.

The SVD, however, is applied separately to each triplet of Wannier orbitals and atomic displacement, so that the tensor is treated as a collection of independent matrices~\cite{luo2024data}: a full set of singular vectors is stored and Fourier transformed for every triplet, and the structure that these matrices have in common is not exploited. Tensor factorizations, in contrast, are well established for other interaction tensors, notably the two-electron integrals of quantum chemistry, through density fitting and tensor hypercontraction~\cite{Dunlap2000,Hohenstein2012,LuYing2015}, and a canonical polyadic
decomposition with built-in exchange symmetry has recently been used to
compress anharmonic phonon--phonon interactions~\cite{Luo2025}, while low-rank quantics tensor trains have been used to represent the Feynman diagrams of multiorbital el-ph models~\cite{Ishida2025}.

Here we introduce a low-rank representation of the \mbox{el-ph} vertex based on the Tucker decomposition~\cite{tucker1966,gillet2022tucker}, which treats it as a single tensor. A single pair of real-space bases, one for the electronic and one for the phonon lattice vectors, is shared by all orbitals and displacements, and the coupling between them is carried by a small dense core tensor, so
that the features common to the whole tensor are stored only once. The factorization is obtained by a sequence of SVDs, through higher-order orthogonal iteration~\cite{BestRank,TensoreApplications}, without adjustable parameters other than the ranks and with a reconstruction error that is known exactly. It acts on the same Wannier-space tensor used by standard interpolation and can therefore replace it in existing workflows without further changes.

During the completion of this work, we became aware of a related preprint by Luo \textit{et al.}~\cite{luo2026}, 
who compress the el-ph vertex with a momentum-conserving canonical polyadic (MCP) decomposition. In that approach the factors carry the band, mode, and momentum indices, crystal momentum conservation and Hermiticity are built into the ansatz, and the factors are obtained by gradient-based minimization of the reconstruction error on the coarse grid. By compressing band and mode indices together with the momenta, it reaches memory requirements that scale linearly with the number of bands and compression factors of two to three orders of magnitude. The representation introduced here is
complementary: it acts in real space, is computed algebraically rather than by a nonlinear optimization, and keeps the band and mode dimensions at full rank, which limits the attainable compression with respect to Ref.~\cite{luo2026} for systems with many bands. 

We characterize how the SVD and the Tucker decomposition recover the real-space structure of the vertex that originates from the localization of the Wannier functions~\cite{Exp_localization}, and compare their memory requirements and interpolation speed. We then assess the accuracy of the observables obtained with the compressed vertex: the phonon-limited hole mobility of silicon, and the isotropic and anisotropic superconducting properties of lead and magnesium diboride. At the same reconstruction error, the Tucker representation requires 2--7 times less memory and interpolates 1.6--3.6 times faster than the SVD, with a comparable accuracy on the superconducting properties and a lower one on the mobility; at the same interpolation cost, its reconstruction error is 3--7 times lower and the observables are reproduced with equal or better accuracy. {Finally, we use the compressed vertex in a DiagMC calculation of the electron polaron in LiF: at the same reconstruction error and for matrix elements evaluated on demand, the Tucker representation uses one quarter of the memory for the short-range factors and increases the sampling rate by a factor of 3.3 with respect to the SVD, and both reproduce the polaron energy of the full tensor within 1\%. 
For this material we also fit our own implementation of the MCP representation of Ref.~\cite{luo2026} to the same tensor,
 which allows a direct comparison of the three representations: it is the most compact and comparably fast on demand, whereas the SVD and Tucker are obtained without a nonlinear fit and have a reconstruction error that tracks the accuracy of the polaron energy more closely.}

The paper is organized as follows. Section~\ref{sec:methodology} introduces the Wannier representation of the \mbox{el-ph} vertex and its SVD and Tucker decompositions, and Sec.~\ref{sec:compdetails} gives the computational details. Section~\ref{sec:results} compares the two decompositions in terms of reconstruction error, memory, and interpolation cost, and presents the results for the observables and for the DiagMC calculation. Section~\ref{sec:discussion} discusses the relation to other factorizations, and Sec.~\ref{sec:conclusions} summarizes our conclusions.

\section{Methodology}
\label{sec:methodology}

\subsection{Wannier representation and slice-wise SVD}
\label{sec:wannier_svd}

\mbox{El-ph} matrix elements can be split into a long-range and a short-range contribution. The long-range part, which arises from the macroscopic electric fields generated by the atomic displacements in polar materials, is treated analytically, in terms of the Born effective charges and the dielectric tensor obtained from DFPT~\cite{Born_charges,Polar,Polar2,Polar3}; recent developments have extended its description beyond the linear regime~\cite{PhysRevB.111.184320,jl6h-yzky,q5sl-wtlp}. The short-range part cannot be written in closed form: it is computed from first principles on coarse momentum grids, with DFPT or finite differences, and is the object compressed in this work.

A standard approach is to transform the short-range tensor from the delocalized Bloch basis to a localized one: maximally localized Wannier functions for the electronic states~\cite{Marzari1997,Souza2001,marzari2012maximally} and a real-space representation for the perturbation potential~\cite{giustino2007electron}. This generalized Fourier transformation, derived in Refs.~\cite{marzari2012maximally,giustino2007electron,luo2024data}, maps the electronic bands $m,n$ onto Wannier orbitals $i,j$, and the phonon mode $\nu$ onto the displacement of atom $\kappa$ along the Cartesian direction $\alpha$, which is now explicit rather than summed over as in Eq.~(\ref{eq:elph_tensor}). Since $\kappa$ and $\alpha$ always appear together, we combine them into a single index $\mu\equiv(\kappa,\alpha)$, which runs over the $N_\mu=3N_{\rm at}$ displacement degrees of freedom of the $N_{\rm at}$ atoms in the unit cell. The resulting object, on which the rest of this work is based, is
\begin{equation}
    g_{ij\mu}(\mathbf{R}_e, \mathbf{R}_p) = \langle i\mathbf{0}_e \,|\, \partial_{p\kappa\alpha} V \,|\, j\mathbf{R}_e \rangle , \qquad \mu\equiv(\kappa,\alpha).
\label{eq:wannier_tensor}
\end{equation}
In Wannier space, the \mbox{el-ph} tensor is thus the overlap between three localized quantities: an electronic orbital centered at the origin, one centered at $\mathbf{R}_e$, and the perturbation potential generated by the displacement $\mu$ in the unit cell at $\mathbf{R}_p$.
Since in the cases considered here the $N_i=N_j$ Wannier orbitals are as many as the interpolated electronic bands, and the $N_\mu=3N_{\rm at}$ displacements are as many as the phonon modes, in the following we also refer to the orbital and displacement dimensions of the tensor as its band and mode dimensions.

The tensor fully characterizes the interaction, as can be seen by transforming the \mbox{el-ph} Hamiltonian~\cite{giustino2017electron} to the Wannier representation~\cite{giustino2007electron,luo2024data,jiang2026firstprinciplesoriginschargetransport}, which gives, to first order in the atomic displacements,
\begin{multline}
H_{\rm el\text{-}ph}=\sum_{\mathbf{R}}\sum_{\substack{ij\mu\\ \mathbf{R}_e\mathbf{R}_p}}
g_{ij\mu}(\mathbf{R}_e,\mathbf{R}_p)\,
c^\dagger_{i\mathbf{R}}\,c_{j\mathbf{R}+\mathbf{R}_e}\\
\times\big(b^\dagger_{\mu\mathbf{R}+\mathbf{R}_p}+b_{\mu\mathbf{R}+\mathbf{R}_p}\big),
\label{eq:elph_hamiltonian}
\end{multline}

where $c^\dagger_{i\mathbf{R}}$ and $c_{i\mathbf{R}}$ create and annihilate an electron in the Wannier orbital $i$ of the unit cell at $\mathbf{R}$, and $b^\dagger_{\mu\mathbf{R}}+b_{\mu\mathbf{R}}$ is the dimensionless displacement operator for the degree of freedom $\mu$ in the same cell~\cite{giustino2017electron,RagniThesis}. Each term describes an electron hopping between two Wannier orbitals while a phonon is absorbed or emitted, with amplitude $g_{ij\mu}(\mathbf{R}_e,\mathbf{R}_p)$. Owing to translational invariance, this amplitude depends only on the relative positions $\mathbf{R}_e$ and $\mathbf{R}_p$. Equation~(\ref{eq:elph_hamiltonian}) is the first-principles generalization of the Holstein model~\cite{HOLSTEIN1959325}, which retains only the on-site term.

The localization of the Wannier functions makes $g_{ij\mu}$ decay rapidly with both $\mathbf{R}_e$ and $\mathbf{R}_p$, so that the inverse transformation can be used to interpolate electronic bands, phonon modes, and matrix elements onto much finer grids, as required for the calculation of observables and for \textit{ab initio} DiagMC~\cite{marzari2012maximally,giustino2007electron,luo2025first}. In practice, matrix elements computed on a coarse grid of the order of $5^3$--$10^3$ points for both electrons and phonons, which require 1--20~GB of memory, are interpolated onto fine grids of the order of $50^3$--$100^3$ points, whose storage would require tens to hundreds of terabytes. The interpolation, however, involves a double sum over the two sets of lattice vectors of the tensor in Eq.~(\ref{eq:wannier_tensor}), whose sizes $N_e$ and $N_p$ are set by the coarse electron and phonon grids. For each pair of fine-grid momenta and each of the $M\equiv N_iN_jN_\mu$ combinations of orbitals and displacement, the cost is therefore $\mathcal{O}(N_eN_p)$.

\begin{figure}[t]
    \includegraphics[width=\linewidth]{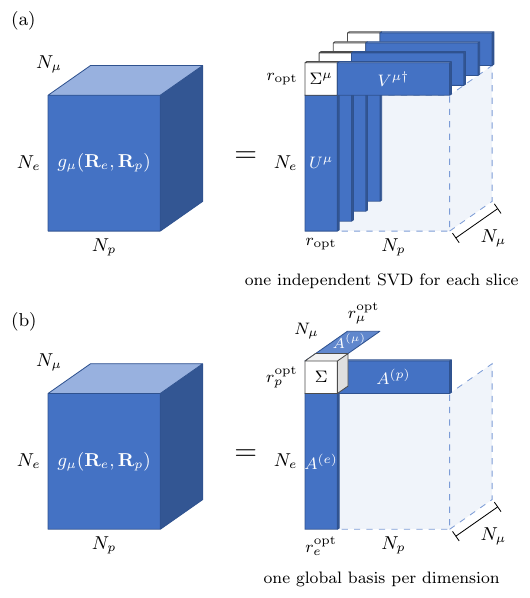}
    \caption{Schematic comparison of the two compression strategies for the \mbox{el-ph} tensor (orbital indices $i,j$ omitted for clarity); the dashed volume marks the dimensions of the reconstructed tensor. (a) Matrix-based approach: each $N_e\times N_p$ slice, one for each phonon index $\mu$, is factorized by its own SVD into $U^{\mu}$, $\Sigma^{\mu}$, and $V^{\mu\dagger}$, truncated at rank $r_{\rm opt}$. (b) Tucker decomposition: the whole tensor is factorized at once into a single core tensor $\Sigma$ and one factor matrix per dimension, $A^{(e)}$, $A^{(p)}$, and $A^{(\mu)}$, whose sizes $r_e$, $r_p$, and $r_\mu$ are the ranks retained along each dimension. The factor matrices thus provide a single basis shared by the whole tensor.}
    \label{fig:svd_vs_tucker}
\end{figure}

In Ref.~\cite{luo2024data}, the low-rank structure of the tensor is exploited through an SVD, in which $g_{ij\mu}(\mathbf{R}_e,\mathbf{R}_p)$, viewed as an $N_e\times N_p$ matrix in the two lattice vectors, is approximated by its $r_{\rm opt}$ largest singular values, with $r_{\rm opt}$ much smaller than the full rank $\min(N_e,N_p)$:
\begin{equation}
g^{(r_{\rm opt})}_{ij\mu}(\mathbf{R}_e,\mathbf{R}_p)=\sum_{r=1}^{r_{\rm opt}}\sigma^{ij\mu}_{r}\,u^{ij\mu}_{r}(\mathbf{R}_e)\,v^{ij\mu\,*}_{r}(\mathbf{R}_p).
\label{eq:g_svd_tensor}
\end{equation}
Here $u^{ij\mu}_r(\mathbf{R}_e)$ and $v^{ij\mu}_r(\mathbf{R}_p)$ are the components of the left and right singular vectors, which play the role of basis vectors: each term of Eq.~(\ref{eq:g_svd_tensor}) is a rank-one matrix built from one pair of them. Following Ref.~\cite{luo2024data}, each singular value $\sigma^{ij\mu}_r$ can be interpreted as the coupling strength between a generalized electron cloud, $\sum_{\mathbf{R}_e}u^{ij\mu}_r(\mathbf{R}_e)\,c^\dagger_{i\mathbf{0}}\,c_{j\mathbf{R}_e}$, and a generalized phonon mode, $\sum_{\mathbf{R}_p}v^{ij\mu\,*}_r(\mathbf{R}_p)\,\big(b^\dagger_{\mu\mathbf{R}_p}+b_{\mu\mathbf{R}_p}\big)$, written here for the unit cell at the origin. In matrix form, each $N_e\times N_p$ matrix $g_{ij\mu}$, which we refer to as a slice of the tensor, is reconstructed as the product $U^{ij\mu}\Sigma^{ij\mu}(V^{ij\mu})^{\dagger}$, with $U^{ij\mu}\in\mathbb{C}^{N_e\times r_{\rm opt}}$, $V^{ij\mu}\in\mathbb{C}^{N_p\times r_{\rm opt}}$, and $\Sigma^{ij\mu}$ the diagonal matrix of the singular values. A separate set of matrices is obtained for each slice, so that the full tensor is treated as a collection of $M$ independent matrices, as illustrated in Fig.~\ref{fig:svd_vs_tucker}(a). Reference~\cite{luo2024data} also introduced a constrained variant that preserves the deformation potential of long-wavelength acoustic phonons; the unconstrained SVD is used here as the reference.

Since the reconstruction error drops rapidly already at low rank, this representation compresses the coarse-grid tensor and speeds up the interpolation: the factorization separates the dependences on $\mathbf{R}_e$ and $\mathbf{R}_p$, so that the double Fourier sum splits into two single sums, and the cost per slice and per pair of momenta decreases from $\mathcal{O}(N_eN_p)$ to $\mathcal{O}\big((N_e+N_p)\,r_{\rm opt}\big)$ when each pair is evaluated independently, as in a Monte Carlo sampling of the momenta. Because the factorizations are independent, however, the cost retains the factor $M$, a full set of singular vectors must be stored and transformed for every slice, and the structure that the slices have in common is not exploited.

\subsection{Tucker representation of the vertex}
\label{sec:tucker}
A tensor-based approach to dimensionality reduction is provided by the Tucker decomposition~\cite{tucker1966,gillet2022tucker}. The \mbox{el-ph} tensor of Eq.~(\ref{eq:wannier_tensor}) is a fifth-order complex tensor, $g\in\mathbb{C}^{N_i\times N_j\times N_\mu\times N_e\times N_p}$, with one dimension for each of its degrees of freedom: the Wannier orbitals $i$ and $j$, the displacement index $\mu$, and the lattice vectors $\mathbf{R}_e$ and $\mathbf{R}_p$. The Tucker decomposition approximates it by a single core tensor of reduced size, $\Sigma\in\mathbb{C}^{r_i\times r_j\times r_\mu\times r_e\times r_p}$, with a rank $r_\xi\leq N_\xi$ retained along each dimension $\xi$, and one factor matrix per dimension, $A^{(\xi)}\in\mathbb{C}^{N_\xi\times r_\xi}$, which maps the core tensor back onto the full one [Fig.~\ref{fig:svd_vs_tucker}(b)]:
\begin{multline}
    g_{ij\mu}(\mathbf{R}_e,\mathbf{R}_p) \simeq
    \sum_{r_i=1}^{r_i^{\rm opt}}\sum_{r_j=1}^{r_j^{\rm opt}}\sum_{r_\mu=1}^{r_\mu^{\rm opt}}\sum_{r_e=1}^{r_e^{\rm opt}}\sum_{r_p=1}^{r_p^{\rm opt}}
    \Sigma_{r_i r_j r_\mu r_e r_p} \\
    \times A^{(i)}_{i r_i}\, A^{(j)}_{j r_j}\, A^{(\mu)}_{\mu r_\mu}\,
             A^{(e)}_{\mathbf{R}_e r_e}\, A^{(p)}_{\mathbf{R}_p r_p} ,
    \label{eq:tucker_decomposition}
\end{multline}
where each index $r_\xi$ runs up to the rank $r_\xi^{\rm opt}$ retained along the dimension $\xi$. The columns of each factor matrix are the basis vectors of the Tucker representation: in contrast to the SVD, a single set of them represents the corresponding degree of freedom across the whole tensor. The core tensor generalizes the diagonal matrix of singular values: its entries weight every combination of basis vectors along the five dimensions and are not restricted to the diagonal.

The physical interpretation of the SVD carries over to the Tucker format. Inserting Eq.~(\ref{eq:tucker_decomposition}) into Eq.~(\ref{eq:elph_hamiltonian}), the interaction is written in terms of generalized electron clouds and generalized phonon modes, which for the unit cell at the origin read
\begin{align}
&\sum_{ij\mathbf{R}_e} A^{(i)}_{ir_i}A^{(j)}_{jr_j}A^{(e)}_{\mathbf{R}_e r_e}\,c^\dagger_{i\mathbf{0}}\,c_{j\mathbf{R}_e}, \nonumber\\
&\sum_{\mu\mathbf{R}_p} A^{(\mu)}_{\mu r_\mu}A^{(p)}_{\mathbf{R}_p r_p}\,\big(b^\dagger_{\mu\mathbf{R}_p}+b_{\mu\mathbf{R}_p}\big), \nonumber
\end{align}
respectively, and are coupled by the core tensor, whose entries $\Sigma_{r_i r_j r_\mu r_e r_p}$ play the role of coupling strengths. In contrast to the SVD, these objects are not tied to a fixed triplet $(i,j,\mu)$ but are shared by the whole tensor, and, since the core tensor is not diagonal, every electron cloud can couple to every phonon mode.

To compute the decomposition of Eq.~(\ref{eq:tucker_decomposition}) we use the higher-order orthogonal iteration (HOOI)~\cite{BestRank,TensoreApplications,gillet2022tucker}, which refines the factor matrices by solving a sequence of truncated SVD problems on matricizations of the tensor, i.e., on the matrices obtained by flattening all the dimensions except one, which is kept as the row index~\cite{MultilinearSVD}. In the following, $g\times_\xi B$ denotes the product of the tensor with a matrix $B$ along the dimension $\xi$, $(g\times_\xi B)_{\dots s\dots}=\sum_{n}g_{\dots n\dots}B_{sn}$, with $n$ running over that dimension~\cite{MultilinearSVD,TensoreApplications}.

The algorithm sweeps over the dimensions $\xi\in\{i,j,\mu,e,p\}$ and, for each of them, performs four steps (see Fig.~4.4 of Ref.~\cite{TensoreApplications}):
\begin{enumerate}
\item The full tensor is projected along all the dimensions except $\xi$, multiplying it by the conjugate transpose of the corresponding factor matrices:
\begin{equation}
\mathcal{Y}^{(\xi)}=g\;\prod_{\xi'\neq\xi}\times_{\xi'}A^{(\xi')\dagger}.
\label{eq:hooi_projection}
\end{equation}
\item The projected tensor is matricized along $\xi$, flattening all the other dimensions into a single one, which gives the matrix $Y^{(\xi)}\in\mathbb{C}^{N_\xi\times\prod_{\xi'\neq\xi}r^{\rm opt}_{\xi'}}$.
\item An SVD is applied to this matrix:
\begin{equation}
Y^{(\xi)}=U^{(\xi)}S^{(\xi)}V^{(\xi)\dagger}.
\label{eq:hooi_svd}
\end{equation}
\item The factor matrix is updated with the $r^{\rm opt}_\xi$ leading left singular vectors:
\begin{equation}
A^{(\xi)}\leftarrow\big[\mathbf{u}^{(\xi)}_1,\dots,\mathbf{u}^{(\xi)}_{r^{\rm opt}_\xi}\big].
\label{eq:hooi_update}
\end{equation}
\end{enumerate}
The factor matrices are initialized with the $r^{\rm opt}_\xi$ leading left singular vectors of the matricization of the full tensor along each dimension, which corresponds to the truncated higher-order SVD (HOSVD)~\cite{MultilinearSVD}. The subsequent sweeps refine this starting point: since the projection of Eq.~(\ref{eq:hooi_projection}) depends on the factor matrices of all the other dimensions, each update accounts for the truncation along the others. The SVD of Eq.~(\ref{eq:hooi_svd}) acts on the projected tensor, which is considerably smaller than the full one, so that the cost of a sweep remains moderate. The sweeps are repeated until a convergence threshold is reached, and the core tensor is finally obtained by projecting the full tensor onto the converged factor matrices:
\begin{equation}
\Sigma=g\times_i A^{(i)\dagger}\times_j A^{(j)\dagger}\times_\mu A^{(\mu)\dagger}\times_e A^{(e)\dagger}\times_p A^{(p)\dagger}.
\label{eq:hooi_core}
\end{equation}

In the present work the ranks are truncated only along the two lattice dimensions, with a common value $r_e=r_p\equiv r_{\rm t}$, while the orbital and displacement dimensions are kept at full rank, $r_\xi=N_\xi$ for $\xi\in\{i,j,\mu\}$. These dimensions are small for the materials considered here, and keeping them complete allows a direct comparison with the SVD; their truncation, which becomes relevant for systems with many bands, is not explored here. The factor matrices $A^{(i)}$, $A^{(j)}$, and $A^{(\mu)}$ are then square and unitary and can be contracted with the core tensor once and for all, so that Eq.~(\ref{eq:tucker_decomposition}) reduces to
\begin{equation}
g_{ij\mu}(\mathbf{R}_e,\mathbf{R}_p)\simeq\sum_{r_e,r_p=1}^{r_{\rm t}}
A^{(e)}_{\mathbf{R}_e r_e}\,\widetilde{\Sigma}^{ij\mu}_{r_e r_p}\,A^{(p)}_{\mathbf{R}_p r_p},
\label{eq:tucker_two_mode}
\end{equation}
with $\widetilde{\Sigma}^{ij\mu}_{r_e r_p}=\sum_{r_ir_jr_\mu}\Sigma_{r_i r_j r_\mu r_e r_p}A^{(i)}_{ir_i}A^{(j)}_{jr_j}A^{(\mu)}_{\mu r_\mu}$. Each slice is thus represented, as in Eq.~(\ref{eq:g_svd_tensor}), by a product of three matrices, with two differences: the outer matrices $A^{(e)}$ and $A^{(p)}$ are the same for all slices, and the inner $r_{\rm t}\times r_{\rm t}$ matrix is dense rather than diagonal. The spatial bases are therefore stored once, $r_{\rm t}(N_e+N_p)$ numbers instead of the $M r_{\rm s}(N_e+N_p)$ of the SVD, where $r_{\rm s}\equiv r_{\rm opt}$ denotes the SVD rank, at the price of $M r_{\rm t}^2$ core entries in place of $M r_{\rm s}$ singular values; the resulting memory requirements are compared in Sec.~\ref{sec:performances}.

The same structure determines the cost of the interpolation. For each pair of fine-grid momenta evaluated independently, the interpolation requires a number of complex multiply--add operations
\begin{subequations}
\label{eq:cost}
\begin{align}
n_{\rm full}   &= M\,N_p\,(N_e+1), \\
n_{\rm SVD}    &= M\,r_{\rm s}\,(N_e+N_p+1), \\
n_{\rm Tucker} &= r_{\rm t}\,(N_e+N_p) + M\,r_{\rm t}\,(r_{\rm t}+1).
\end{align}
\end{subequations}
In the full and SVD representations every slice requires its own Fourier sums, so that the cost carries the factor $M$ throughout. In the Tucker format the Fourier sums act only on the two shared factor matrices, at a cost $r_{\rm t}(N_e+N_p)$ that does not grow with the number of bands and modes; the matrix elements then follow from the contraction with the core tensor, at a cost $M r_{\rm t}(r_{\rm t}+1)$ that does not depend on the coarse grid. Only the first, smaller term of $n_{\rm Tucker}$ therefore grows with the size of the coarse grid, and linearly, whereas $n_{\rm full}$ grows quadratically and $n_{\rm SVD}$ linearly with the prefactor $M$. These counts refer to momenta evaluated on demand, as in a Monte Carlo sampling; for calculations on fixed fine grids the transformed singular vectors or factor matrices can be precomputed and stored~\cite{luo2024data}; the two regimes are compared for DiagMC in Sec.~\ref{sec:diagmc}.

The construction has several properties that are useful in practice. The HOSVD starting point is obtained from one SVD per dimension, and its truncations are nested, so that a single decomposition provides the starting point for all ranks. The HOOI sweeps then lower the reconstruction error monotonically; since they converge to a local optimum of a nonconvex problem, the resulting factorization is quasi-optimal rather than optimal~\cite{TensoreApplications}. No parameters other than the ranks have to be chosen. Because the columns of each factor matrix are orthonormal, being singular vectors [Eq.~(\ref{eq:hooi_update})], the error of the compressed tensor $\tilde g$ is known exactly from the norm of the core tensor, $\|g-\tilde g\|^2=\|g\|^2-\|\Sigma\|^2$, so that $|\Sigma_{r_i r_j r_\mu r_e r_p}|^2$ directly measures the weight carried by the corresponding combination of basis vectors; for the HOSVD starting point the error is bounded a priori by the sum of the squared singular values discarded along each dimension~\cite{MultilinearSVD}. Finally, with the orbital and displacement dimensions kept at full rank, the representation is invariant under any unitary rotation of the Wannier orbitals or of the displacement basis that does not depend on the lattice vector: such a rotation is absorbed by the core tensor and leaves the spatial bases and the error unchanged. The slice-wise SVD does not have this property, since a rotation mixes the slices and changes their individual singular values.

At equal rank the two representations are not equivalent. The SVD provides the best approximation of each slice separately, whereas the Tucker format constrains all slices to a common pair of bases and therefore needs a higher rank to reach the same reconstruction error; each additional unit of rank, however, costs much less in both memory and operations, as long as $r_{\rm t}\ll N_e+N_p$. For this reason the two decompositions are compared in the following at equal reconstruction error and at equal interpolation cost, rather than at equal rank.

\section{Computational details}
\label{sec:compdetails}

\subsection{First-principles calculations}
All first-principles calculations were performed on the clusters of Austrian Scientific Computing (ASC). The computational workflow proceeds in several distinct stages. First, we compute the ground-state electron and phonon properties on a coarse momentum grid from first principles, utilizing density-functional theory (DFT) and density-functional perturbation theory (DFPT)~\cite{baroni2001phonons} as implemented in the \textsc{Quantum ESPRESSO} suite~\cite{Giannozzi_2009,Giannozzi_2017}. These coarse-grid quantities, comprising the electronic Hamiltonian, the dynamical matrices, and the electron--phonon interactions, are subsequently mapped into a highly localized real-space Wannier representation via the \textsc{Wannier90}~\cite{Pizzi2020,marzari2012maximally} and \textsc{EPW}~\cite{ponce2016epw,giustino2007electron} codes.

All observables were computed with the standard implementations in \textsc{EPW}~\cite{ponce2016epw}, using the definitions of Refs.~\cite{ponce2018towards,ponce2020first,ponce2021first} for the drift mobility and the linearized Boltzmann transport equation, and of Ref.~\cite{margine2013electron} for the Eliashberg spectral function, the coupling strength, and the isotropic and anisotropic Migdal--Eliashberg equations. The compressed tensors replace only the Wannier-space vertex read by \textsc{EPW}, so that every observable is computed with exactly the same equations and parameters as the reference calculation with the full tensor.

\subsection{Silicon}
The electronic wavefunctions were expanded in a plane-wave basis set with a kinetic energy cutoff of 40~Ry, employing the PBE exchange--correlation functional~\cite{Perdew1996} and an ultrasoft pseudopotential. The electronic states and phonon perturbations were initially sampled on $\Gamma$-centered $11\times11\times11$ $\mathbf{k}$- and $\mathbf{q}$-point meshes. To efficiently evaluate the \mbox{el-ph} matrix elements, $g_{mn\nu}(\mathbf{k}, \mathbf{q})$, over the dense Brillouin-zone meshes required for accurate macroscopic calculations~\cite{giustino2017electron}, we transformed the electronic Hamiltonian, dynamical matrix, and electron--phonon vertex to a maximally localized Wannier function representation~\cite{marzari2012maximally}, retaining the four valence bands of silicon. The fine-grid integration of the scattering rates was performed on highly dense $200\times200\times200$ $\mathbf{k}$- and $\mathbf{q}$-point meshes, employing an adaptive smearing scheme and restricting the calculations to an active energy window of 0.6~eV around the Fermi level.

\subsection{Lead}
The setup follows Ref.~\cite{margine2013electron}, except for the pseudopotential. First-principles calculations of bulk fcc lead were performed utilizing the local density approximation and a fully relativistic, norm-conserving pseudopotential that includes the $5d$ electrons in the valence, with a kinetic energy cutoff of 80~Ry. Spin--orbit coupling was not included in the calculations. The electronic states and phonon perturbations were initially sampled on a $\Gamma$-centered $16\times16\times16$ $\mathbf{k}$-point mesh and an $8\times8\times8$ $\mathbf{q}$-point mesh. The Wannier subspace was constructed from four Pb $sp^3$-like projections, while the five lowest-lying bands were excluded to isolate the four-band manifold relevant to the electronic structure near the Fermi level.
The fine-grid integration of the matrix elements and phonon frequencies was performed on dense $40\times40\times40$ $\mathbf{k}$- and $\mathbf{q}$-point meshes. These calculations employed an energy window of 0.4~eV around the Fermi level, an electron--phonon energy-conserving smearing of 0.1~eV, a Matsubara frequency cutoff of 0.05~eV, and a fixed Coulomb pseudopotential of $\mu_c^* = 0.1$. The Migdal--Eliashberg equations were solved on the imaginary axis at each temperature, and the gap $\Delta_0(T)$ was taken at the lowest Matsubara frequency. At 0.3~K we verified that this choice does not affect the comparison by continuing the gap to the real frequency axis with Pad\'{e} approximants~\cite{margine2013electron} (Supplemental Material~\cite{SM}).

\subsection{Magnesium diboride}
The setup follows Ref.~\cite{margine2013electron}. First-principles calculations of bulk hexagonal MgB$_2$ were performed utilizing the local density approximation and non-relativistic, norm-conserving pseudopotentials with a kinetic energy cutoff of 60~Ry. The ground-state electronic structure was calculated on a $\Gamma$-centered $24\times24\times24$ $\mathbf{k}$-point mesh, while phonon perturbations and the subsequent coarse electron--phonon matrix elements were computed on $6\times6\times6$ $\mathbf{k}$- and $\mathbf{q}$-point meshes. The electron--phonon interaction was interpolated within a five-dimensional Wannier subspace consisting of two B $p_z$-like orbitals, one for each B atom, and three B--B bond-centered $\sigma$-like orbitals, alongside the remaining low-energy orbital character needed to reproduce the electronic bands near the Fermi level~\cite{margine2013electron}. {Magnesium orbitals were explicitly excluded from this projection manifold because Mg acts primarily as an electron donor; the relevant electronic states driving superconductivity at the Fermi level are almost entirely derived from the boron sublattice~\cite{margine2013electron, giustino2017electron}}.
The fine-grid integration of the matrix elements and phonon frequencies was performed on dense $60\times60\times60$ $\mathbf{k}$- and $30\times30\times30$ $\mathbf{q}$-point meshes. These calculations employed an energy window of 0.2~eV around the Fermi level, an electron--phonon energy-conserving smearing of 0.05~eV, a Matsubara frequency cutoff of 1.0~eV, and a fixed Coulomb pseudopotential of $\mu_c^* = 0.16$. The gap distribution $\Delta_{n\mathbf{k}}(T)$ was taken at the lowest Matsubara frequency, and the quasiparticle density of states was obtained from the gap continued to the real frequency axis by Pad\'{e} approximants~\cite{margine2013electron}.

\subsection{Lithium fluoride and diagrammatic Monte Carlo}
The short-range vertex of LiF was computed on an $8^3$ coarse grid and transformed to the Wannier representation with four Wannier functions for the conduction band, which gives $M=96$ slices with $N_e=617$ and $N_p=725$ lattice vectors; the long-range Fr\"ohlich contribution was evaluated analytically~\cite{Polar,Polar2,Polar3}.
{For rocksalt LiF (lattice parameter 7.6742~bohr), the DFT and DFPT calculations were performed with \textsc{Quantum ESPRESSO} 7.5, employing the PBE exchange--correlation functional~\cite{Perdew1996} and scalar-relativistic optimized norm-conserving Vanderbilt pseudopotentials~\cite{Hamann2013} from the PseudoDojo standard set~\cite{vanSetten2018}. The plane-wave cutoffs were 96~Ry for the wavefunctions and 384~Ry for the charge density. The electronic states and phonon perturbations were sampled on $\Gamma$-centered $8\times8\times8$ $\mathbf{k}$- and $\mathbf{q}$-point meshes. The dielectric tensor and the Born effective charges were computed by DFPT, and the long-range polar contribution was separated in \textsc{EPW} 6.0~\cite{Lee2023}. The four conduction-band Wannier functions were constructed with \textsc{Wannier90} 3.1.0 from Li $s$ and $p$ projections, freezing the lowest conduction band throughout the Brillouin zone.}

The DiagMC calculations sample the Green's function of the electron $G(\mathbf{k},\tau)$ {at the conduction-band minimum, $\mathbf{k}=0$,} at zero temperature and $\tau=240$~eV$^{-1}$, with electron and phonon momenta on $\Gamma$-centered grids of $n^3$ points~\cite{DiagMC,DiagMc2,HahnThesis,RagniThesis}. The polaron energy $E_{\rm p}$ is obtained from the average of the {negative} logarithmic derivative of the diagram weight with respect to $\tau$, and the quasiparticle weight $Z$ from the fraction of the central part of the imaginary-time interval in which no phonon line is present. {At $n=100$ and $120$, each calculation comprises $9.6\times10^{10}$ Monte Carlo steps distributed over 32 independent chains for the full tensor and the 64-term MCP fit, and 24 for each of the other compressed vertices. For the $n=12$ comparison in Fig.~\ref{fig:lif_mcp}(b), each run comprises $5.12\times10^{10}$ steps. The statistical errors are obtained with the jackknife method.} The full tensor and its compressed representations were used with identical simulation parameters, and the sampling rates were measured on the same node (two Intel Xeon Gold 6248 processors, 40 cores) with one thread per Markov chain. Further details are given in the Supplemental Material~\cite{SM}.

{The DiagMC calculations of the LiF polaron were performed with our in-house \textit{ab initio} implementation.}

\subsection{Low-rank factorization}
The low-rank factorization is inserted between the two stages as an independent
Python layer, which reads the Wannier-space \mbox{el-ph} tensor written by \textsc{EPW},
factorizes it and writes it back in the same format, leaving the downstream
workflow unmodified. We used \textsc{SciPy}~\cite{2020SciPy-NMeth} for the SVD and the HOOI
implementation of \textsc{TensorLy}~\cite{TensorLy} for Tucker. Operating on the
full coarse-grid tensor, this step requires up to $48$~GB depending on the size
of the initial tensor. Although HOOI is algorithmically more involved than a
plain SVD, its overhead is small and confined to this preprocessing, performed
once per material, hence negligible compared to the subsequent interpolation,
observables evaluation or \textit{ab initio} DiagMC simulation.

\section{Results}
\label{sec:results}
We first compare the SVD and Tucker decompositions in terms of reconstruction error, real-space structure of the compressed tensor, memory requirements, and interpolation speed. We then use the compressed tensors to compute observables of prototypical materials: the hole mobility of Si, and the isotropic and anisotropic superconducting properties of Pb and MgB$_2$, respectively. Finally, we apply the compressed vertex to a DiagMC calculation of the electron polaron in LiF.

\subsection{Reconstruction error and real-space structure}
\label{sec:low_rank_properties}

Throughout this work, the accuracy of a compressed tensor $\tilde g$ is measured by the squared relative Frobenius reconstruction error in Wannier space,
\begin{equation}
  \varepsilon_g=\frac{\|g-\tilde g\|^2}{\|g\|^2},\qquad
  \|g\|^2=\sum_{ij\mu}\sum_{\mathbf{R}_e\mathbf{R}_p}\big|g_{ij\mu}(\mathbf{R}_e,\mathbf{R}_p)\big|^2,
  \label{eq:frob_error}
\end{equation}
i.e., the fraction of the total weight of the tensor that is lost in the compression. For the SVD, $\varepsilon_g$ is the sum of the discarded squared singular values of all slices divided by $\|g\|^2$; for Tucker, $\varepsilon_g=1-\|\Sigma\|^2/\|g\|^2$ (Sec.~\ref{sec:tucker}). Note that $\varepsilon_g$ measures the compression of the tensor, not the error on the interpolated matrix elements or on the observables. As in Sec.~\ref{sec:tucker}, $r_{\rm s}$ denotes the SVD rank and $r_{\rm t}$ the Tucker rank along the two lattice dimensions; ranks are also given in percent of the full rank $\min(N_e,N_p)$.

\begin{figure}[ht]
    \centering
    \includegraphics[width=\linewidth]{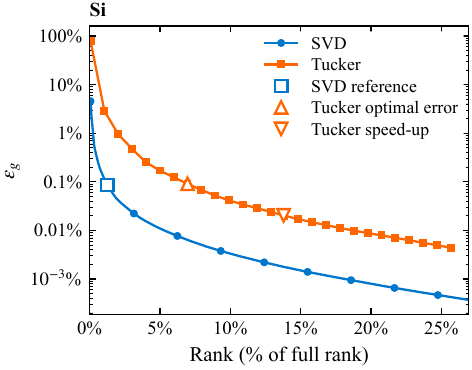}
    \caption{Reconstruction error of SVD and Tucker as a function of the rank for Si, measured as the squared relative Frobenius error of the compressed Wannier-space tensor [Eq.~(\ref{eq:frob_error})]. Markers indicate the reference
ranks (Sec.~\ref{sec:performances}) used for the reconstruction analysis and the interpolation of observables:
the SVD reference rank (square), and the Tucker ranks at equal error (upward triangle) and equal
speed-up (downward triangle).}
    \label{fig:frob_error}
\end{figure}

Figure~\ref{fig:frob_error} shows the reconstruction error of the two decompositions as a function of the rank for Si; the behavior is qualitatively the same for Pb and MgB$_2$ [Figs.~S3(a) and S6(a) of the Supplemental Material~\cite{SM}]. Both curves consist of a fast initial decay, over the first few percent of the full rank, followed by a much slower tail, in which $\log\varepsilon_g$ decreases approximately linearly with the rank. The fast decay reflects the low-rank nature of the tensor, which originates from the localization of the Wannier functions and of the perturbation potential.

At a given rank the error of Tucker is larger than that of the SVD. As anticipated in Sec.~\ref{sec:tucker}, Tucker uses a single pair of bases for all slices, and therefore captures first the features common to the whole tensor, whereas the SVD finds the optimal basis of each slice separately and, at the same rank, retains $M$ times more basis vectors. Two facts, discussed below, compensate for this: the two decompositions retain different parts of the tensor, and the lower cost of Tucker per unit rank allows it to reach the same reconstruction error at a higher rank with less memory and time.

We fix the SVD reference rank, used in Sec.~\ref{sec:performances} and for the observables, at the onset of the slow regime, where the error has dropped to a value $\varepsilon_{\rm th}$ of the order of $10^{-3}$ that depends on the material (Table~\ref{tab:optimal_error_performances}).

\begin{figure*}[t]
  \centering
 \includegraphics[width=\textwidth]{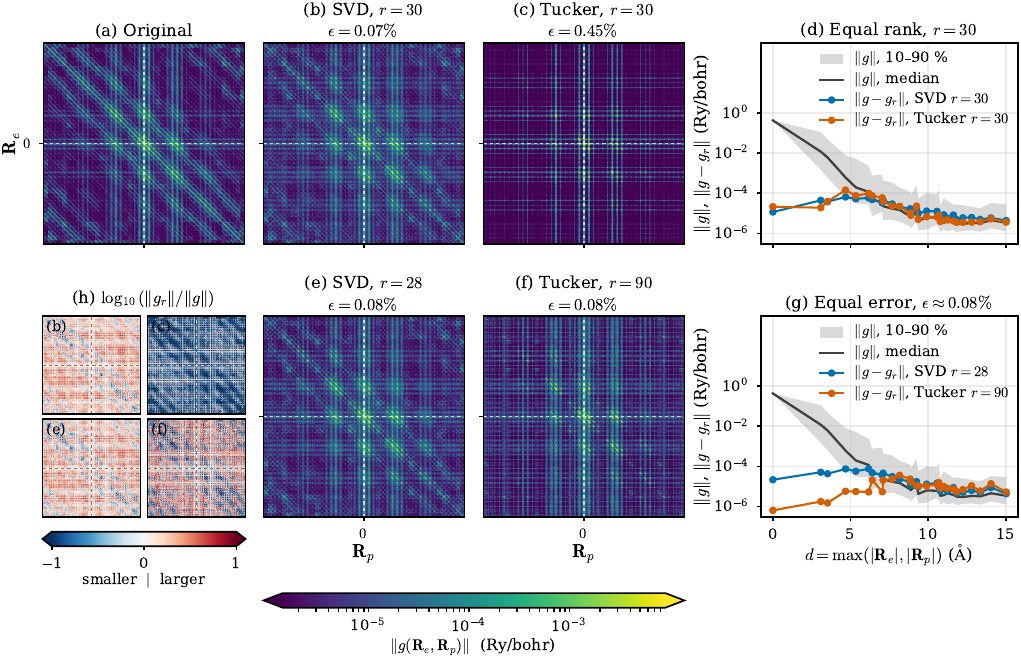}
    \caption{Real-space structure of the reconstruction for MgB$_2$ on a $6\times6\times6$ coarse grid ($N_e=N_p=301$ lattice vectors).
  (a)~Norm over bands and modes, $\|g(\mathbf{R}_e,\mathbf{R}_p)\|$, of the original tensor, with the
  lattice-vector indices flattened and the origin at the center (dashed lines:
  $\mathbf{R}_e=\mathbf{0}$ and $\mathbf{R}_p=\mathbf{0}$).
  (b,c)~SVD and Tucker reconstructions at equal rank, $r=30$ ($\varepsilon_g=0.07\%$ and $0.45\%$).
  (e,f)~Reconstructions at equal error, $\varepsilon_g\approx0.08\%$: SVD with $r=28$, Tucker with $r=90$.
  All amplitude maps share the same logarithmic color scale, from the 10th to the 99.9th percentile of
  the original amplitude; values outside this range are clipped.
  (d,g)~Amplitude of the original tensor (median, gray line; 10th--90th percentile, shaded) and median
  amplitude of the residual $\|g-g_r\|$ of each method, in shells of distance
  $d=\max(|\mathbf{R}_e|,|\mathbf{R}_p|)$ from the origin, at equal rank (d) and equal error (g).
  (h)~Amplitude ratio $\log_{10}(\|g_r\|/\|g\|)$ for the reconstructions (b), (c), (e) and (f): red,
  reconstructed amplitude larger than the original; blue, smaller.}
  \label{fig:heatmaps}
\end{figure*}

The real-space structure of the tensor and of its reconstructions is shown in Fig.~\ref{fig:heatmaps} for MgB$_2$. 
The maps display the amplitude of the tensor summed over bands and
modes, with the lattice-vector indices flattened and the origin
at the center of each axis. The original tensor [Fig.~\ref{fig:heatmaps}(a)] has a sparse geometric structure: horizontal and
vertical patterns, corresponding to a fixed position of the final electronic state and of the
perturbing potential, respectively, modulate the amplitude over a large fraction of the map, while
diagonal structures run approximately along $\mathbf{R}_e\simeq\mathbf{R}_p$. These features follow
directly from the spatial localization of the Wannier functions and of the perturbation.

The two decompositions reconstruct these structures in qualitatively different ways. Tucker recovers the horizontal and vertical patterns first, while the diagonals emerge only progressively with rank. Owing to localization, the cross-like structures have a similar shape in all bands and modes, and a decomposition that uses a single spatial basis for all slices captures such shared structures first. The SVD, with an independent basis for each slice, recovers the pattern more uniformly, with the cross and the diagonals both present at low rank. The difference is most evident at equal rank [Fig.~\ref{fig:heatmaps}(b,c)], where the SVD is also more accurate thanks to its larger number of singular vectors, but it persists at equal error [Fig.~\ref{fig:heatmaps}(e,f)]: the SVD reproduces the full pattern over a slightly brighter background, while Tucker reproduces the region around the origin and leaves a weak background of horizontal and vertical stripes in the outer part of the map. These effects are a consequence of the truncation: the projection onto a low-rank basis lowers the norm of the tensor as a whole but not of each entry, and its residual decays with distance more slowly than the tensor [Fig.~\ref{fig:heatmaps}(d,g)], so that where the tensor is weak the reconstructed amplitude can be either larger or smaller than the original [Fig.~\ref{fig:heatmaps}(h)].

Panels (d) and (g) of Fig.~\ref{fig:heatmaps} quantify this picture. For each shell of distance $d=\max(|\mathbf{R}_e|,|\mathbf{R}_p|)$ from the origin, they compare the distribution of the amplitude of the original tensor with the median amplitude of the residual $\|g-g_r\|$, where $g_r$ is the reconstruction at rank $r$. The amplitude of the tensor decays by more than three orders of magnitude between the origin and the outermost shells. Close to the origin, where the largest entries are located, Tucker leaves the smaller residual: by about a factor of two for nearest neighbors at equal rank [Fig.~\ref{fig:heatmaps}(d)], despite a total error six times larger, and by more than an order of magnitude at equal error [Fig.~\ref{fig:heatmaps}(g)], up to $d\approx6$~\AA. The SVD, in turn, is more accurate at intermediate distances at equal rank and in the outermost shells at equal error. Beyond $d\approx6$--$7$~\AA, the residual of both methods becomes comparable to the amplitude of the tensor itself, so that in these shells the reconstructed amplitude differs from the original by factors of order unity, in either direction. These shells contribute little to the total error, since their entries are orders of magnitude smaller than the dominant ones near the origin. Panel (h) maps this effect through the ratio $\|g_r\|/\|g\|$. Of the entries visible in the maps, about 28\% are more than twice as large as in the original for the SVD, at both ranks, and 33\% for Tucker at $r=90$, whereas Tucker at $r=30$ mostly removes amplitude, with 73\% of them less than half as large as in the original.

\subsection{Memory and interpolation cost}
\label{sec:performances}

\begin{figure*}[t]
  \centering
  \includegraphics[width=\textwidth]{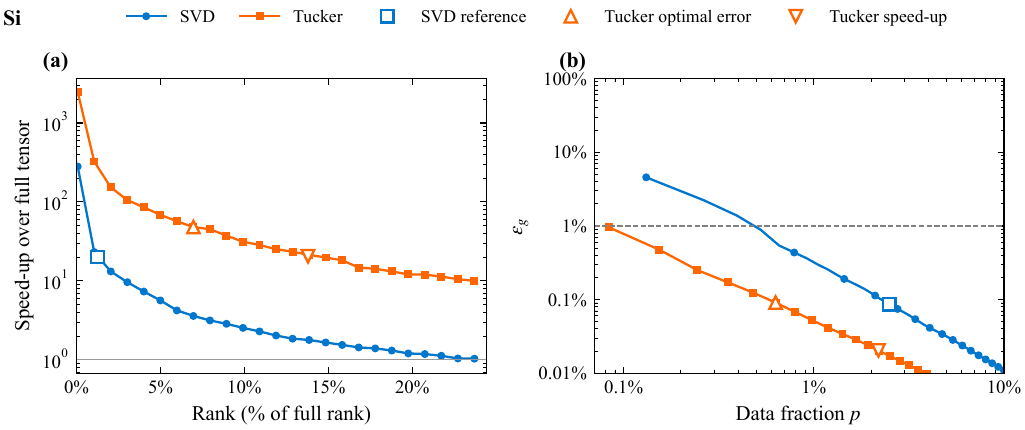}
  \caption{Performance of the low-rank representations of the electron--phonon tensor of Si
  ($11^3$ coarse grid, $N_e=N_p=1523$ lattice vectors, $N_i=N_j=4$, $N_\mu=6$) for slice-wise SVD (blue
  circles) and two-mode Tucker decomposition (orange squares).
  (a)~Speed-up of the Wannier-to-Bloch interpolation over the full tensor, per independent
  $(\mathbf{k},\mathbf{q})$ pair and measured with 64 threads, as a function of the retained rank (in \% of the full rank).
  (b)~Squared relative reconstruction error $\varepsilon_g$ as a function of the
  retained data fraction $p$, i.e.\ the number of stored elements relative to the full tensor
  [Eq.~\eqref{eq:memory}]; the dashed line marks $\varepsilon_g=1\%$.
  Open symbols mark the reference ranks of Tables~\ref{tab:optimal_error_performances}
  and~\ref{tab:optimal_speed_performances}: the SVD reference (square), the Tucker rank with the
  same reconstruction error (upward triangle) and the Tucker rank with the same speed-up
  (downward triangle).}
  \label{fig:performances}
\end{figure*}

We now compare the memory requirements and the interpolation speed of the two decompositions. Figure~\ref{fig:performances} shows them for Si; the trends are qualitatively the same for the other two materials [Figs.~S3(b,c) and S6(b,c) of the Supplemental Material~\cite{SM}].

We quantify the memory compression through the retained data fraction $p$, i.e., the number of stored elements relative to the $M N_e N_p$ elements of the full tensor:
\begin{subequations}
\label{eq:memory}
\begin{align}
  p_{\rm SVD}&=\frac{r_{\rm s}\,(N_e+N_p+1)}{N_e N_p},
  \label{eq:memory_svd}\\
  p_{\rm Tucker}&=\frac{M r_{\rm t}^2+(N_e+N_p)\,r_{\rm t}+N_i^2+N_j^2+N_\mu^2}{M N_e N_p}.
  \label{eq:memory_tucker}
\end{align}
\end{subequations}
The SVD keeps a separate set of singular vectors and singular values for each of the $M$ slices, whereas Tucker stores a single pair of spatial factor matrices together with the core tensor and the three small orbital and displacement factors. At equal rank $r$, Tucker therefore requires a fraction $\simeq r/(N_e+N_p)+1/M$ of the memory of the SVD, so that at equal data fraction it can retain a much higher rank. This more than compensates for its slower convergence with rank: at the same data fraction Tucker yields a lower reconstruction error than the SVD [Fig.~\ref{fig:performances}(b)].

The interpolation speed-up over the full tensor [Fig.~\ref{fig:performances}(a)] is measured for momentum pairs evaluated independently (Sec.~\ref{sec:tucker}). At the same rank Tucker is faster than the SVD throughout, as expected from Eq.~(\ref{eq:cost}): the Fourier sums over the lattice vectors are performed once, for the shared bases, rather than for each of the $M$ slices. On a single thread, the measured times follow the operation counts of Eq.~(\ref{eq:cost}) for coarse grids from $6^3$ to $11^3$ and for all ranks (Fig.~S2 of the Supplemental Material~\cite{SM}): for Si on the $11^3$ grid, the measured speed-ups are $38\times$ for the SVD at $r_{\rm s}=20$, and $162\times$ and $49\times$ for Tucker at $r_{\rm t}=100$ and 200, against ratios of the operation counts of 38, 175 and 50. 

The speed-ups of Fig.~\ref{fig:performances}(a) and of the tables below are instead measured with 64 threads on the same machine (AMD EPYC 7713), as in typical production calculations. Threading is most effective for the full tensor, whose matrix products are the largest: for Si it gains a factor of about 12 with respect to a single thread, against about 5.6 for the SVD and 3.9 for Tucker. The speed-ups over the full tensor are therefore lower than the ratios of the operation counts, $20\times$ and $48\times$ at the reference ranks of Si (Table~\ref{tab:optimal_error_performances}) against 40 and 158, and the reduction is larger for Tucker. The gain of Tucker over the SVD quoted in the following is thus a conservative estimate: at the reference ranks of Si it is 2.4, against 3.9 from the operation counts, which the single-thread timings follow. All the speed-ups are measured values, which depend on the hardware, on the number of threads, and on the implementation; the details of the benchmarks are given in the Supplemental Material~\cite{SM}.

\begin{figure}[t]
  \centering
  \includegraphics[width=\linewidth]{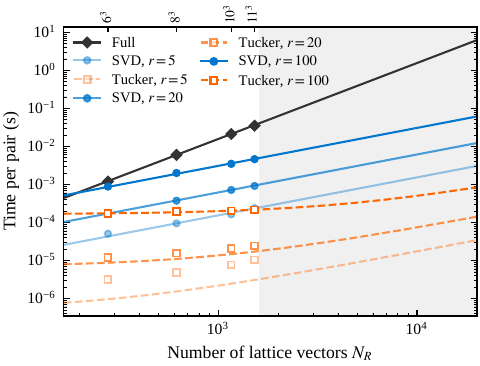}
  \caption{Interpolation time per $(\mathbf{k},\mathbf{q})$ pair for Si as a
  function of the number of lattice vectors $N_R\equiv N_e=N_p$, for the full
  tensor (black diamonds), the slice-wise SVD (blue circles) and Tucker
  (orange open squares) at fixed ranks $r=5$, 20 and 100 (light to dark).
  Markers: single-thread times, averaged over 1000 independent random pairs,
  on coarse grids from $6^3$ to $11^3$ (top axis), corresponding to
  $N_R=279$, 617, 1163 and 1523. Lines: cost model, Eq.~(\ref{eq:cost}),
  multiplied by a time constant fitted for each method (Supplemental
  Material~\cite{SM}). Shaded area: extrapolation of the model beyond the
  largest computed grid.}
  \label{fig:cost_model}
\end{figure}

We can additionally quantify how the interpolation performance depends on the
size of the coarse grid. Figure~\ref{fig:cost_model} shows the interpolation
times measured for Si on different coarse grids. They are in good agreement
with the cost model of Eq.~(\ref{eq:cost}), once the operation counts are
multiplied by a time constant determined experimentally for each method. The
exception is Tucker at low rank, where the number of tensor operations is so
small that their cost becomes comparable to, or lower than, the overhead from
other sources, such as memory access, which leads to a larger disagreement.

On the log-log scale of Fig.~\ref{fig:cost_model}, the times of the full
tensor and, at fixed rank, of the SVD follow straight lines, i.e., power laws
in $N_R$, with exponents close to 2 and 1, respectively, as expected from
Eq.~(\ref{eq:cost}). Tucker instead shows two regimes: its cost is nearly
constant as long as the contraction with the core tensor dominates in
Eq.~(\ref{eq:cost}), namely for $N_R\ll M r_{\rm t}/2$, and grows linearly
with $N_R$ for much larger grids. The crossover, $N_R\approx M r_{\rm t}/2$,
corresponds to $N_R\approx240$, 960 and 4800 for the ranks shown in the
figure, $r_{\rm t}=5$, 20 and 100.

An advantage of the Tucker representation is thus, at fixed rank, a region of nearly flat cost
with respect to the grid size, whose extent increases with the selected rank.
This relaxes the computational limitation on the size of the initial coarse
grid, so that larger grids can be used to obtain a better converged vertex, as long as the rank required for a given
reconstruction error does not grow appreciably with the grid; this is expected from the localization of the vertex, since the
lattice vectors added by a larger grid carry little weight. In
Si, reconstruction errors of about $10^{-3}$ are reached for
$r_{\rm t}\approx100$, for which the crossover lies at several $10^3$ lattice
vectors, beyond the largest grid computed here. The cost model predicts a
similar behavior for Pb and MgB$_2$: at the ranks that give the most accurate
observables presented below, $r_{\rm t}\approx170$ and 130
(Table~\ref{tab:optimal_speed_performances}), the crossover is at about
$4\times10^3$ and $1.4\times10^4$ lattice vectors, respectively, well above
the $N_R=617$ and 301 of the grids used here. Since the cost of the SVD at
fixed rank grows linearly with $N_R$, the speed-up of Tucker over the SVD
increases with the size of the grid throughout this region, until it saturates at about $M r_{\rm s}/r_{\rm t}$ well beyond the crossover.

\subsection{Comparison at equal error and at equal speed-up}
Since the two decompositions are not equivalent at equal rank (Sec.~\ref{sec:tucker}), we compare them, and later their impact on the observables, according to two criteria for the choice of the reference ranks. {The comparison is made in the context of a realistic multithreaded calculation: unless otherwise stated, the speed-ups in this section are measured with 64 threads and can therefore differ from the ratios of the operation counts of Eq.~(\ref{eq:cost}). Single-thread values, which follow the operation counts more closely, are compared with them in Table~\ref{tab:single_thread}: on a single thread the measured speed-ups agree with the ratios of the operation counts to within about 12\%, whereas with 64 threads they are lower, by up to a factor of six for Tucker at equal error in Pb.}

In the \textit{optimal error} criterion, the two decompositions are compared at the same reconstruction error: the SVD is taken at its reference rank (Sec.~\ref{sec:low_rank_properties}), with error $\varepsilon_{\rm th}$, and Tucker at the rank that gives the same error, to within the spacing of the sampled ranks. The corresponding reference points are marked by a square for the SVD and an upward triangle for Tucker in Figs.~\ref{fig:frob_error} and~\ref{fig:performances}, and in Figs.~S3 and S6 of the Supplemental Material~\cite{SM}. Table~\ref{tab:optimal_error_performances} reports, for each material, the threshold, the selected ranks, the data fraction and the measured interpolation speed-up. At the same reconstruction error, Tucker improves both metrics for the three materials: it interpolates faster by a factor of 2.4 for Si ($48\times$ vs.\ $20\times$), 3.6 for Pb ($27\times$ vs.\ $7.7\times$) and 1.6 for MgB$_2$ ($7.8\times$ vs.\ $4.8\times$), and stores a fraction of the data smaller by a factor of about 4, 7 and 2, respectively. These gains are obtained at a higher Tucker rank, as expected from its slower convergence with rank, and are smallest for MgB$_2$, where both decompositions need a larger fraction of the full rank to reach the threshold. {On a single thread and at the same ranks, the gain in speed of Tucker over the SVD is larger, 3.5 for Si, 6.2 for Pb and 1.7 for MgB$_2$ (Table~\ref{tab:single_thread}), closer to the ratios of the operation counts, 3.9, 7.3 and 1.9, respectively.}

{The differences between the materials are partly due to the size of the coarse grid. As discussed
in Sec.~\ref{sec:performances}, as long as the contraction with the core
tensor dominates, the cost of Tucker is nearly independent of the grid, so
that its advantage over both the full tensor and the SVD increases with the
number of lattice vectors. MgB$_2$, with the smallest grid ($N_R=301$) and a
relatively high Tucker rank, therefore has the smallest gains. Its grid is,
however, far from the limit of the flat region, so that Tucker would allow a
larger coarse grid at almost no additional interpolation cost, and with a
larger speed-up: according to the operation counts, at fixed ranks, doubling
$N_R$ would increase the cost of Tucker by only about 3\%, while that of the SVD
would double. For Pb ($N_R=617$), at the lower rank selected here, the grid is
closer to this limit, and the same doubling would
increase the Tucker cost by about 40\%, still less than for the SVD. Its
smaller grid is compensated by the lower rank allowed by the looser threshold,
which gives the largest gain over the SVD among the three materials.}

The advantage does not rely on the particular choice of the threshold. For Si, where the comparison can be made over the whole range of sampled ranks, Tucker interpolates 1.8--3.1 times faster and stores 2.5--5.4 times less data than the SVD of equal or lower error, for all reconstruction errors between $5\times10^{-3}$ and $5\times10^{-5}$ {(Table~S4 of the Supplemental Material~\cite{SM})}; the speed gain tends to increase and the memory gain to decrease as the error is reduced.

\begin{table}[htbp]
    \centering
    \caption{Optimal error criterion. For each material, the reconstruction error $\varepsilon_{\rm th}$ at which the two decompositions are compared (in parentheses), the rank selected for the SVD and for Tucker (in \% of the full rank), the corresponding data fraction $p$ [Eq.~(\ref{eq:memory})] and the speed-up of the interpolation over the full tensor, measured with 64 threads.}
    \label{tab:optimal_error_performances}
    \makebox[\linewidth]{%
        \begin{tabular}{l c c c c c c}
            \toprule
            \multirow{2}{*}{\shortstack{Material\\($\varepsilon_{\rm th}$)}}
            & \multicolumn{2}{c}{Rank}
            & \multicolumn{2}{c}{Data fraction}
            & \multicolumn{2}{c}{Speed-up} \\
            \cmidrule(lr){2-3} \cmidrule(lr){4-5} \cmidrule(lr){6-7}
            & \cellcolor{lightblue}SVD & \cellcolor{lightorange}Tucker
            & \cellcolor{lightblue}SVD & \cellcolor{lightorange}Tucker
            & \cellcolor{lightblue}SVD & \cellcolor{lightorange}Tucker \\
            \midrule
            Si ($9\times10^{-4}$) & \cellcolor{lightblue}1.25\% & \cellcolor{lightorange}6.96\%
                               & \cellcolor{lightblue}2.5\% & \cellcolor{lightorange}0.63\%
                               & \cellcolor{lightblue}20$\times$ & \cellcolor{lightorange}48$\times$ \\
            Pb ($4.4\times10^{-3}$) & \cellcolor{lightblue}2.27\% & \cellcolor{lightorange}6.00\%
                               & \cellcolor{lightblue}4.5\% & \cellcolor{lightorange}0.61\%
                               & \cellcolor{lightblue}7.7$\times$ & \cellcolor{lightorange}27$\times$ \\
            MgB$_2$ ($1\times10^{-3}$) & \cellcolor{lightblue}7.31\% & \cellcolor{lightorange}26.9\%
                               & \cellcolor{lightblue}14.6\% & \cellcolor{lightorange}7.5\%
                               & \cellcolor{lightblue}4.8$\times$ & \cellcolor{lightorange}7.8$\times$ \\
            \bottomrule
        \end{tabular}%
    }
\end{table}

Exploiting the performance margin of Tucker, we also consider the opposite, \textit{equivalent speed-up} criterion. The SVD rank is chosen as before, while the Tucker reference rank is the one that provides the same measured interpolation speed-up as the SVD; it is marked by a downward triangle in Figs.~\ref{fig:frob_error} and~\ref{fig:performances}. In this way the margin is used to reach a higher rank, which improves the accuracy at the same measured computational cost. For Si this rank, about 14\% of the full rank, is close to the one at which the operation counts of the two representations coincide, $r_{\rm t}\simeq224$ for $r_{\rm s}=19$; in general, Eq.~(\ref{eq:cost}) gives $r_{\rm t}\lesssim\sqrt{r_{\rm s}(N_e+N_p)}$ for Tucker to be the cheaper representation. {For Pb and MgB$_2$ the ranks selected here exceed this
estimate, because they are chosen to give the same speed-up as the SVD with 64
threads; on a single thread, Tucker is slower than the SVD at these
ranks (Table~\ref{tab:single_thread}: $11\times$ against $23\times$ for Pb and $5.6\times$ against $7.2\times$ for MgB$_2$).} Table~\ref{tab:optimal_speed_performances} shows that, at the same speed-up, the Tucker decomposition has a reconstruction error lower by a factor of 3 to 7 ($2\times10^{-4}$ vs.\ $9\times10^{-4}$ for Si, $6.8\times10^{-4}$ vs.\ $4.4\times10^{-3}$ for Pb, $3.5\times10^{-4}$ vs.\ $1\times10^{-3}$ for MgB$_2$), with direct implications for the calculation of the observables. The price is a much higher rank, so that the memory advantage of Tucker is preserved only for Si ($2.2\%$ vs.\ $2.5\%$ of the data), while for Pb and MgB$_2$ it stores more data than the SVD ($9.0\%$ vs.\ $4.5\%$ and $17.9\%$ vs.\ $14.6\%$). Intermediate choices between the two criteria are also possible.

\begin{table}[htbp]
    \centering
    \vspace{15pt}
    \caption{Equivalent speed-up criterion. For each material, the common speed-up of the interpolation over the full tensor (in parentheses), the reconstruction error $\varepsilon_g$ [Eq.~(\ref{eq:frob_error})] of the SVD and of Tucker at this speed-up, the corresponding ranks (in \% of the full rank) and the data fraction $p$ [Eq.~(\ref{eq:memory})]. The SVD ranks are those of Table~\ref{tab:optimal_error_performances}.}
    \label{tab:optimal_speed_performances}
    \makebox[\linewidth]{%
        \begin{tabular}{l c c c c c c}
            \toprule
            \multirow{2}{*}{\shortstack{Material\\(Speed-up)}}
            & \multicolumn{2}{c}{Rec. error}
            & \multicolumn{2}{c}{Rank}
            & \multicolumn{2}{c}{Data fraction} \\
            \cmidrule(lr){2-3} \cmidrule(lr){4-5} \cmidrule(lr){6-7}
            & \cellcolor{lightblue}SVD & \cellcolor{lightorange}Tucker
            & \cellcolor{lightblue}SVD & \cellcolor{lightorange}Tucker
            & \cellcolor{lightblue}SVD & \cellcolor{lightorange}Tucker \\
            \midrule
            Si (20$\times$) & \cellcolor{lightblue}$9\times10^{-4}$ & \cellcolor{lightorange}$2\times10^{-4}$
                               & \cellcolor{lightblue}1.25\% & \cellcolor{lightorange}13.8\%
                               & \cellcolor{lightblue}2.5\% & \cellcolor{lightorange}2.2\% \\
            Pb (7.7$\times$) & \cellcolor{lightblue}$4.4\times10^{-3}$ & \cellcolor{lightorange}$6.8\times10^{-4}$
                               & \cellcolor{lightblue}2.27\% & \cellcolor{lightorange}28.0\%
                               & \cellcolor{lightblue}4.5\% & \cellcolor{lightorange}9.0\% \\
            MgB$_2$ (4.8$\times$) & \cellcolor{lightblue}$1\times10^{-3}$ & \cellcolor{lightorange}$3.5\times10^{-4}$
                               & \cellcolor{lightblue}7.31\% & \cellcolor{lightorange}41.9\%
                               & \cellcolor{lightblue}14.6\% & \cellcolor{lightorange}17.9\% \\
            \bottomrule
        \end{tabular}%
    }
\end{table}

\begin{table*}[t]
    \centering
    \caption{Speed-up of the interpolation over the full tensor at the reference ranks of Tables~\ref{tab:optimal_error_performances} and~\ref{tab:optimal_speed_performances} (optimal error and equivalent speed-up criteria), measured on a single thread and with 64 threads, compared with the ratios of the operation counts of Eq.~(\ref{eq:cost}). The SVD rank is the same in the two criteria. Timings for 1000 independent pairs for Si and 4000 for Pb and MgB$_2$.}
    \label{tab:single_thread}
    \begin{tabular}{l c c c c c c c c c}
        \toprule
        & \multicolumn{3}{c}{SVD} & \multicolumn{3}{c}{Tucker (equal error)} & \multicolumn{3}{c}{Tucker (equal speed-up)} \\
        \cmidrule(lr){2-4} \cmidrule(lr){5-7} \cmidrule(lr){8-10}
        Material & 1 thread & 64 threads & counts & 1 thread & 64 threads & counts & 1 thread & 64 threads & counts \\
        \midrule
        Si      & 42$\times$  & 20$\times$  & 40  & 147$\times$ & 48$\times$  & 158 & 46$\times$  & 22$\times$  & 46 \\
        Pb      & 23$\times$  & 7.7$\times$ & 22  & 143$\times$ & 27$\times$  & 162 & 11$\times$  & 7.7$\times$ & 11 \\
        MgB$_2$ & 7.2$\times$ & 4.8$\times$ & 6.9 & 13$\times$  & 7.8$\times$ & 13  & 5.6$\times$ & 4.8$\times$ & 5.6 \\
        \bottomrule
    \end{tabular}
\end{table*}

\subsection{Transport and superconducting properties}

We now assess how the compression affects physical observables: the phonon-limited hole mobility of Si, and the superconducting properties of Pb and MgB$_2$, two conventional superconductors that have been extensively characterized from first principles~\cite{margine2013electron,Floris_2005,Sanna_2007}. Pb is treated within the isotropic Migdal--Eliashberg formalism, MgB$_2$ within the fully anisotropic one.

In all cases the electron and phonon properties are computed on the coarse grid and transformed to the Wannier representation with \textsc{EPW}~\cite{ponce2016epw} (Sec.~\ref{sec:compdetails}). At this stage the Wannier-space vertex is replaced by its SVD or Tucker approximation, and \textsc{EPW} is then used without modifications to interpolate the matrix elements $g_{mn\nu}(\mathbf{k},\mathbf{q})$ onto the fine grids and to compute the observables. The calculations with the full and with the compressed tensors therefore differ only in the vertex, and the rank along the two lattice dimensions is the only parameter that is varied. All errors are given with respect to the calculation with the full tensor, at the reference ranks of the two criteria of Tables~\ref{tab:optimal_error_performances} and~\ref{tab:optimal_speed_performances}, which give the corresponding memory and speed gains.

\subsubsection{Hole mobility of Si}

The hole mobility of Si is computed at a carrier concentration of $10^{15}$~cm$^{-3}$ between 100 and 500~K from the iterative solution of the linearized Boltzmann transport equation (BTE)~\cite{ponce2020first,ponce2021first}. The matrix elements enter through the scattering rates, i.e., through $|g_{mn\nu}(\mathbf{k},\mathbf{q})|^2$ together with the energy-conservation conditions for phonon absorption and emission~\cite{grimvall1981electron}.

Under the optimal error criterion (Table~\ref{tab:optimal_error_performances}), where Tucker interpolates 2.4 times faster than the SVD, the mobility obtained with Tucker is the less accurate one [Fig.~\ref{fig:mob_comparison}(a) and Table~S1 of the Supplemental Material~\cite{SM}]: its mean absolute error (MAE) over the temperature range is $304$~cm$^2$/Vs, corresponding to a relative error of $17\%$, dominated by the low-temperature region, where the mobility is largest and the deviation reaches $24\%$ at 100~K; the SVD gives $70.7$~cm$^2$/Vs and $3.9\%$, with a largest deviation of $5.2\%$, also at 100~K. Under the equivalent speed-up criterion (Table~\ref{tab:optimal_speed_performances}), where both representations are about 20 times faster than the full tensor, Tucker is the more accurate one [Fig.~\ref{fig:mob_comparison}(b)]: its MAE is $22.0$~cm$^2$/Vs and its relative error $1.2\%$, three times smaller than those of the SVD, and its largest deviation, $3.7\%$, occurs at 500~K, whereas the SVD still deviates most at low temperature.

At the reference ranks of the optimal error criterion, the error of both compressions is largest at 100~K, the lowest temperature considered, where scattering by long-wavelength acoustic phonons dominates.
Reference~\cite{luo2024data} showed that the coupling to these phonons is particularly sensitive to the truncation, and that the resulting error on the mobility of Si is removed by a constrained decomposition that preserves the acoustic deformation potential. Neither of the decompositions compared here is constrained. The larger error of Tucker at the same $\varepsilon_g$ shows that the reconstruction error alone does not determine the accuracy of this observable. This is consistent with the different real-space distribution of the residual of the two decompositions (shown for MgB$_2$ in Fig.~\ref{fig:heatmaps}): $\varepsilon_g$ is dominated by the large short-range entries of the tensor, which Tucker reproduces better than the SVD, whereas at equal $\varepsilon_g$ its residual is larger in the outer shells, which enter the long-wavelength matrix elements with the same weight as the others. A constraint of the kind introduced in Ref.~\cite{luo2024data} can be imposed on the Tucker format as well, which we leave for future work; without it, the error is reduced systematically by increasing the rank, as the results at equal speed-up show.

\begin{figure*}[tbp]
    \centering
    \includegraphics[width=\textwidth]{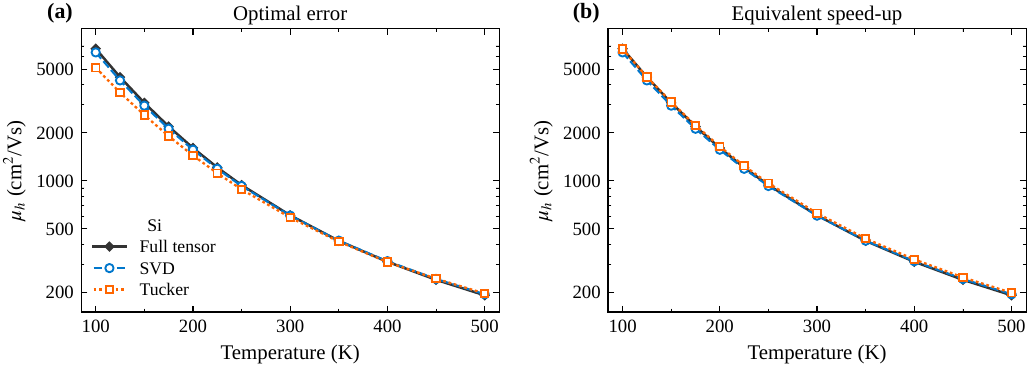}
    \caption{Hole mobility of silicon computed with the full tensor and with the SVD- and Tucker-compressed tensors, under the (a) optimal error and (b) equivalent speed-up criteria. The corresponding errors are listed in Table~S1 of the Supplemental Material.}
    \label{fig:mob_comparison}
\end{figure*}

\subsubsection{Isotropic superconductivity of Pb}

The superconducting properties of Pb are computed between 0.3 and 8.0~K from the isotropic Migdal--Eliashberg equations on the imaginary frequency axis~\cite{migdal1958interaction,eliashberg1960interactions,margine2013electron}. The \mbox{el-ph} interaction enters through the isotropic Eliashberg spectral function $\alpha^2F(\omega)$, from which the coupling strength $\lambda$ is obtained~\cite{margine2013electron}, i.e., through $|g_{mn\nu}(\mathbf{k},\mathbf{q})|^2$ averaged over the Fermi surface. As superconducting gap we take, at each temperature, the solution at the lowest Matsubara frequency, $\Delta_0(T)\equiv\Delta(i\omega_0)$ with $\omega_0=\pi T$. We compare $\Delta_0(T)$, $\alpha^2F(\omega)$ and the cumulative coupling strength $\lambda(\omega)$~\cite{giustino2017electron,margine2013electron} and, since $\alpha^2F(\omega)$ is noisy, also its two integrals, $\lambda$ and the logarithmic average phonon frequency $\omega_{\rm log}$ (Supplemental Material~\cite{SM}).

\begin{figure*}[tbp]
    \centering
    \includegraphics[width=\textwidth]{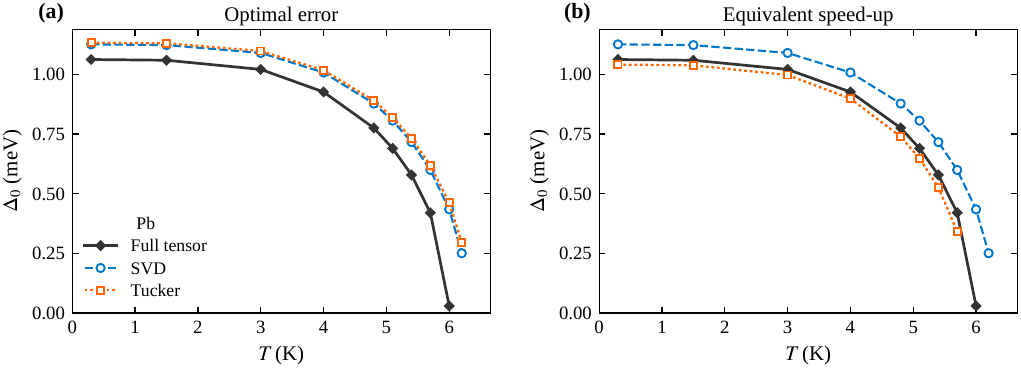}
    \caption{Superconducting gap $\Delta_0(T)$ of lead computed with the full tensor and with the SVD- and Tucker-compressed tensors, under the (a) optimal error and (b) equivalent speed-up criteria. The corresponding errors are listed in Table~S2 of the Supplemental Material; $\alpha^2F(\omega)$ and $\lambda(\omega)$ are shown in Figs.~S4 and S5.}
    \label{fig:superconducting_observables}
\end{figure*}

Under the optimal error criterion, Tucker interpolates 3.6 times faster than the SVD ($27\times$ vs.\ $7.7\times$, Table~\ref{tab:optimal_error_performances}) with a similar accuracy on all the observables [Fig.~\ref{fig:superconducting_observables}(a), Figs.~S4 and S5, Table~S2]: the relative errors of Tucker and of the SVD are $14\%$ and $12\%$ on $\Delta_0(T)$ between 0.3 and 5.7~K (MAE $0.11$ and $0.10$~meV), $3.5\%$ and $3.7\%$ on $\lambda(\omega)$, $4.5\%$ and $3.8\%$ on $\alpha^2F(\omega)$, and $3.9\%$ and $3.8\%$ on $\lambda$. Both compressed tensors slightly overestimate $\lambda$, and hence the gap; the relative deviation of the gap grows close to $T_c$, where $\Delta_0$ vanishes, and at the lowest temperature, 0.3~K, it is $6.7\%$ for Tucker and $6.0\%$ for the SVD.

Under the equivalent speed-up criterion, Tucker is more accurate on all the curves [Fig.~\ref{fig:superconducting_observables}(b)]: with respect to the SVD, the relative error decreases from $12\%$ to $4.6\%$ on $\Delta_0(T)$, from $3.7\%$ to $1.5\%$ on $\lambda(\omega)$, from $3.8\%$ to $1.2\%$ on $\alpha^2F(\omega)$, and from $3.8\%$ to $1.3\%$ on $\lambda$; at 0.3~K the gap is reproduced within $2.0\%$, against $6.0\%$. In contrast to the SVD, Tucker slightly underestimates $\lambda$ and the gap. The logarithmic average frequency $\omega_{\rm log}$ is reproduced with the same error, $0.18\%$, by both methods.

\subsubsection{Anisotropic superconductivity of \texorpdfstring{MgB$_2$}{MgB2}}

The two-gap superconductivity of MgB$_2$ requires the fully anisotropic Migdal--Eliashberg equations~\cite{migdal1958interaction,eliashberg1960interactions,margine2013electron}, which retain the band and momentum dependence of the \mbox{el-ph} interaction and thus resolve the different coupling strengths of the $\sigma$ and $\pi$ sheets of the Fermi surface~\cite{giustino2017electron,margine2013electron}. Here the matrix elements enter through the band- and momentum-resolved couplings $\lambda_{n\mathbf{k},m\mathbf{k+q}}$, proportional to $|g_{mn\nu}(\mathbf{k},\mathbf{q})|^2$~\cite{margine2013electron}. The equations are solved on the imaginary axis between 10 and 48~K, and, as for Pb, we take the momentum-resolved gap at the lowest Matsubara frequency, $\Delta_{n\mathbf{k}}(T)\equiv\Delta_{n\mathbf{k}}(i\omega_0)$. We compare four quantities: the distribution of $\Delta_{n\mathbf{k}}(T)$, summarized by the mean gaps $\Delta_\sigma(T)$ and $\Delta_\pi(T)$ of the two sheets; the Eliashberg spectral function, through $\lambda(\omega)$, $\lambda$ and $\omega_{\rm log}$; the quasiparticle density of states (QDOS); and the distribution of $\lambda_{n\mathbf{k},m\mathbf{k+q}}$~\cite{giustino2017electron,margine2013electron}.

\begin{figure*}[tbp]
    \centering
    \includegraphics[width=\textwidth]{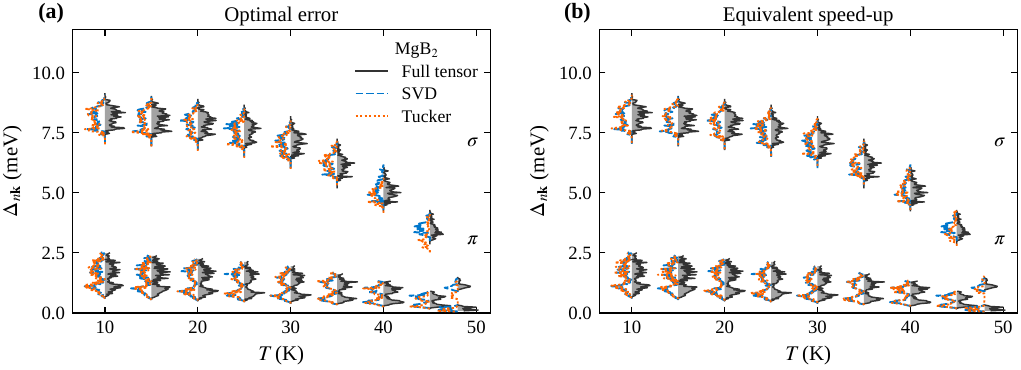}
    \caption{Distribution of the anisotropic superconducting gap $\Delta_{n\mathbf{k}}$ of MgB$_2$ as a function of temperature, computed with the full tensor and with the SVD- and Tucker-compressed tensors, under the (a) optimal error and (b) equivalent speed-up criteria. At each temperature the distribution of the full tensor is drawn to the right (shaded) and those of the compressed tensors to the left; the upper and lower groups correspond to the $\sigma$ and $\pi$ sheets. The corresponding errors are listed in Table~S3 of the Supplemental Material; $\alpha^2F(\omega)$, the quasiparticle density of states and the distribution of $\lambda_{n\mathbf{k},m\mathbf{k}+\mathbf{q}}$ are shown in Figs.~S7--S9.}
    \label{fig:mgb2_comprehensive_comparison}
\end{figure*}

Under the optimal error criterion, the gain in speed of Tucker over the SVD is the smallest of the three materials ($7.8\times$ vs.\ $4.8\times$, Table~\ref{tab:optimal_error_performances}), since a larger fraction of the full rank is needed. Both compressions reproduce the two-gap structure [Fig.~\ref{fig:mgb2_comprehensive_comparison}(a)], with integrated relative errors below $2\%$ on both gaps between 10 and 45~K. The SVD is more accurate on $\Delta_\sigma(T)$ ($0.57\%$, against $1.8\%$ for Tucker; MAE $0.038$ and $0.12$~meV), {while on $\Delta_\pi(T)$ the two methods are comparable: the error over the whole range is smaller for the SVD ($0.83\%$ against $1.3\%$), but between 10 and 30~K it is smaller for Tucker ($0.45\%$ against $0.65\%$).} Tucker is more accurate on the distribution of $\lambda_{n\mathbf{k},m\mathbf{k+q}}$ ($4.1\%$, against $5.3\%$ for the SVD), on $\alpha^2F(\omega)$ ($0.50\%$ against $0.85\%$), on $\lambda(\omega)$ ($0.40\%$ against $0.64\%$) and on $\lambda$ ($0.43\%$ against $0.73\%$); the QDOS and $\omega_{\rm log}$ are reproduced within $0.02\%$ and $0.2\%$ by both (Figs.~S7--S9 and Table~S3).

Under the equivalent speed-up criterion, Tucker is more accurate on all the quantities considered [Fig.~\ref{fig:mgb2_comprehensive_comparison}(b)]: with respect to the SVD, the error decreases from $0.57\%$ to $0.37\%$ on $\Delta_\sigma(T)$ and from $0.83\%$ to $0.47\%$ on $\Delta_\pi(T)$; at 10~K the $\sigma$ gap is reproduced within $0.02\%$ (against $0.25\%$); the error on the QDOS is reduced by about a factor of two ($0.0049\%$ against $0.011\%$), and that on the distribution of $\lambda_{n\mathbf{k},m\mathbf{k+q}}$ decreases from $5.3\%$ to $2.0\%$. The improvement is particularly large for $\alpha^2F(\omega)$ and its integrals: the error decreases from $0.85\%$ to $0.14\%$ on $\alpha^2F(\omega)$, from $0.64\%$ to $0.048\%$ on $\lambda(\omega)$, from $0.73\%$ to $0.033\%$ on $\lambda$ and from $0.16\%$ to $0.028\%$ on $\omega_{\rm log}$. {For both superconductors the error of Tucker on $\lambda$ decreases with the reconstruction error, from $3.9\%$ to $1.3\%$ for Pb and from $0.43\%$ to $0.033\%$ for MgB$_2$, i.e., it is reduced systematically by increasing the rank.}

In summary, at the same reconstruction error the Tucker representation, which is 1.6--3.6 times faster and 2--7 times more compact than the SVD, reproduces the superconducting properties of Pb and MgB$_2$ with a comparable accuracy and the hole mobility of Si with a lower one. At the same interpolation cost it is more accurate on the mobility, on the gaps of both superconductors and on all the other quantities, except $\omega_{\rm log}$ of Pb, which both methods reproduce with the same error.

\subsection{Diagrammatic Monte Carlo for the electron polaron in LiF}
\label{sec:diagmc}

{As a final test we use the compressed vertex in an \textit{ab initio} DiagMC calculation, the setting in which matrix elements are evaluated at momenta generated along the Markov chain~\cite{luo2025first}. We consider the electron polaron in LiF, a prototypical ionic insulator whose polarons have been studied from first principles with the \textit{ab initio} polaron equations~\cite{Sio2019,LafuenteBartolome2022}, and with DiagMC~\cite{luo2025first}. The \mbox{el-ph} vertex is the sum of the long-range Fr\"ohlich contribution, which is evaluated analytically~\cite{Polar,Polar2,Polar3} and is not affected by the compression, and of the short-range part, which is interpolated from the Wannier representation on an $8^3$ coarse grid. The conduction band is described by four Wannier functions, so that with $N_\mu=6$ the short-range tensor consists of $M=96$ slices, with $N_e=617$ and $N_p=725$. We sample the Green's function of the electron $G(\mathbf{k}=0,\tau)$ at zero temperature, at the imaginary time $\tau=240$~eV$^{-1}$ and with electron and phonon momenta on $\Gamma$-centered grids of $n^3$ points, with $n=100$ and $120$~\cite{DiagMC,DiagMc2,HahnThesis,RagniThesis}; the details of the calculation are given in the Supplemental Material~\cite{SM}.}

{We compare three representations of the short-range vertex, used with identical simulation parameters: the full tensor, the SVD at rank $r_{\rm s}=20$ ($\varepsilon_g=8.0\times10^{-3}$), at the onset of the slow regime of the error, and the Tucker decomposition at the rank that gives the same reconstruction error, $r_{\rm t}=75$ ($\varepsilon_g=8.1\times10^{-3}$), and at the rank that gives the same cost as the SVD, $r_{\rm t}=150$ ($\varepsilon_g=3.9\times10^{-3}$).}

\begin{figure*}[t]
    \centering
    \includegraphics[width=\textwidth]{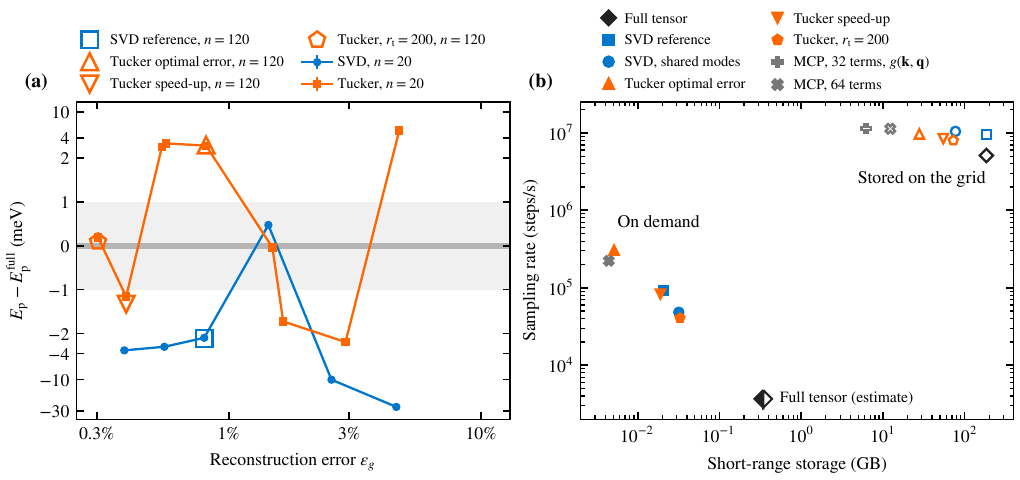}
    \caption{{DiagMC for the electron polaron in LiF. (a) Deviation of the polaron energy from the result of the full tensor as a function of the reconstruction error $\varepsilon_g$, for $n=20$ (small symbols; lines are guides to the eye) and $n=120$ (large open symbols). Error bars are statistical. The dark band is the statistical error of the full tensor at $n=120$, the light band marks $\pm1$~meV; the vertical axis is linear between $-2$ and $2$~meV and logarithmic outside. (b) Sampling rate in Monte Carlo steps per second as a function of short-range storage at $n=120$ on 40 cores. Filled symbols denote on-demand evaluation and open symbols denote Fourier sums stored on the grid. The half-filled diamond gives the on-demand rate for the full tensor estimated from the time per vertex evaluation. All other rates were measured directly. SVD reference: $r_{\rm s}=20$; Tucker optimal error: $r_{\rm t}=75$; Tucker speed-up: $r_{\rm t}=150$; SVD, shared modes: one SVD per orbital pair, 800 singular values in total; MCP, 64 terms: the form of Ref.~\cite{luo2026} fitted to the same tensor; MCP, 32 terms: the same form fitted to the interpolated vertex $g(\mathbf{k},\mathbf{q})$ (Table~S5 of the Supplemental Material~\cite{SM}).}}
    \label{fig:diagmc}
\end{figure*}

{Figure~\ref{fig:diagmc}(a) shows the deviation of the polaron energy $E_{\rm p}$, measured from the conduction-band minimum, from the result of the full tensor. With the full tensor we obtain $E_{\rm p}=-377.87\pm0.06$~meV at $n=120$ (Table~\ref{tab:diagmc}); the SVD gives $-380.24\pm0.06$~meV, and Tucker gives $-374.75\pm0.07$~meV at equal error and $-379.20\pm0.07$~meV at equal cost. The deviations of $-2.4$, $+3.1$ and $-1.3$~meV are below 1\% of $E_{\rm p}$, but well above their statistical uncertainty of 0.1~meV. We find no statistically significant dependence of these deviations on the momentum grid for the grids tested between $n=20$ and $n=120$, although $E_{\rm p}$ itself changes by more than 100~meV (Table~\ref{tab:diagmc} for $n=100$ and Fig.~S12 of the Supplemental Material~\cite{SM}). At equal error the two decompositions are therefore of comparable accuracy, whereas at equal cost the deviation of Tucker is smaller by a factor of about 2. For both decompositions the deviation changes sign with the rank, so that a small deviation at a single rank does not imply convergence; with Tucker at $r_{\rm t}=200$ it is reduced to $+0.09\pm0.09$~meV {at $n=120$, compared with $+0.44\pm0.03$~meV at $n=12$}. On the $n=12$ grid the deviation of the SVD is still $-2.51\pm0.04$~meV at rank 49 and becomes $+0.42\pm0.03$~meV at rank 300, where the SVD stores $90\%$ of the data and agrees within the statistical uncertainty with Tucker at rank 200 ($9.6\%$ of the data). The quasiparticle weight, $Z=0.0423\pm0.0001$ with the full tensor, changes by $+0.4\%$ with the SVD, which is comparable to the statistical uncertainty of this difference, and by $+5.4\%$ and $-2.5\%$ with Tucker at equal error and at equal cost (Table~\ref{tab:diagmc}).}

{The electron polaron of LiF is dominated by the Fr\"ohlich term, and the compression acts only on the short-range vertex. The contribution of the latter to $E_{\rm p}$ cannot be separated, since the two parts of the vertex interfere at every order. Its magnitude can be estimated in second-order perturbation theory, where the short-range vertex lowers the energy by 31--33~meV on the grids with $n=8$, $12$ and $20$, of which 10--12~meV are due to the interference. Taking this second-order estimate as a characteristic energy scale, we find that the deviations at $n=120$ amount to about 8\% of this scale for the SVD and 10\% and 4\% for Tucker at equal error and at equal cost, respectively.}
These fractions are of the order of the relative error of the vertex itself, $\sqrt{\varepsilon_g}\approx9\%$ at $\varepsilon_g=8\times10^{-3}$ and 6\% at $3.9\times10^{-3}$. Since the energy is quadratic in the total vertex, the error of the short-range part enters at first order, through its products with the long-range part and with the retained short-range part, and has no definite sign; deviations of this size are therefore expected, and they need not decrease monotonically with the rank [Fig.~\ref{fig:diagmc}(a)].

{The cost is compared in Fig.~\ref{fig:diagmc}(b) and in Table~\ref{tab:diagmc}. For on-demand evaluation, the short-range tensor occupies 344~MB and its factors occupy 21~MB for the SVD and 5 and 19~MB for Tucker at equal error and at equal cost, respectively. On the same node with one thread per Markov chain, we measure $9.26\times10^4$ steps/s for the SVD and $3.07\times10^5$ steps/s for Tucker at equal error. We estimate the rate for the full tensor from the time per vertex evaluation (Supplemental Material~\cite{SM}). Relative to this estimate, the gains are about 25 for the SVD and 84 and 23 for Tucker at equal error and at equal cost, compared with operation-count ratios of 17, 66 and 18 from Eq.~(\ref{eq:cost}). The full tensor exceeds the processor cache capacity, which may contribute to this difference. At equal error the measured sampling rate is thus 3.3 times higher for Tucker than for the SVD and its factors occupy one quarter of the memory, similar to the gains of 2.4 in speed and about 4 in memory found for Si, whose tensor has the same number of slices (Table~\ref{tab:optimal_error_performances}).}

{Since the sampled momenta lie on a grid, the Fourier sums can also be carried out once for every momentum of the grid and stored. For Tucker at equal error, storing the sums increases the sampling rate from $3.07\times10^5$ to $9.70\times10^6$ steps/s, a factor of about 32. For the full tensor the estimated gain exceeds $10^3$. At $n=120$ the tables occupy 185~GB for the full tensor, 186~GB for the SVD, and 28 and 55~GB for Tucker at equal error and at equal cost. For the compressed representations most of the time is then not spent on the vertex, and the gains over the full tensor are reduced to 1.9 for the SVD, and to 1.9 and 1.7 for Tucker. In this regime the advantage of Tucker is the smaller memory}: the tables of the SVD are as large as those of the full tensor, whereas those of Tucker at equal error are about 6.6 times smaller. Since the size of the tables grows as $n^3$, on-demand evaluation remains the only option when they exceed the available memory, as for finer momentum grids or larger manifolds, and there the factor of 3.3 in sampling rate over the SVD applies. 
For comparison, our 64-term fit of the MCP form of Ref.~\cite{luo2026}, described in Sec.~\ref{sec:discussion}, gives $2.23\times10^5$ steps/s on demand and
 $1.13\times10^7$ steps/s with stored factors (12~GB), close to the $1.14\times10^7$ steps/s obtained with the 32-term fit to the band-projected vertex (6~GB).

\begin{table*}[t]
    \centering
    \caption{DiagMC for the electron polaron in LiF with the full, SVD-compressed and Tucker-compressed short-range vertex: rank, reconstruction error $\varepsilon_g$, storage for the short-range representation and gain in sampling rate over the full tensor at $n=120$, for matrix elements evaluated on demand and with the Fourier sums stored for every momentum of the grid, polaron energy $E_{\rm p}$ with statistical errors, and quasiparticle weight $Z$ (statistical error 0.0001). The on-demand gains use the estimated rate of the full tensor. {This estimate introduces a relative uncertainty of about 20\% in these gains, which cancels in the ratio of the measured Tucker and SVD rates.} The last row refers to our fit of the MCP form of Ref.~\cite{luo2026} with 64 terms (Sec.~\ref{sec:discussion}); almost all of its reconstruction error ($7.0\times10^{-4}$ of $7.1\times10^{-4}$) comes from tensor entries that have zero weight in the interpolation and are not included in the fit. Further representations are listed in Table~S5 of the Supplemental Material~\cite{SM}.}
    \label{tab:diagmc}
    \footnotesize
    \begin{tabular}{l c c c c c c c c c}
        \toprule
        & & & \multicolumn{2}{c}{On demand} & \multicolumn{2}{c}{Stored} & \multicolumn{2}{c}{$E_{\rm p}$ (meV)} & $Z$ \\
        \cmidrule(lr){4-5} \cmidrule(lr){6-7} \cmidrule(lr){8-9}
        Representation & Rank & $\varepsilon_g$ & Memory (MB) & Rate gain & Memory (GB) & Rate gain & $n=100$ & $n=120$ & $n=120$ \\
        \midrule
        Full tensor & -- & 0 & 344 & 1 & 185 & 1 & $-372.53\pm0.06$ & $-377.87\pm0.06$ & $0.0423$ \\
        SVD & 20 & $8.0\times10^{-3}$ & 21 & 25 & 186 & 1.9 & $-374.84\pm0.06$ & $-380.24\pm0.06$ & $0.0424$ \\
        Tucker (equal error) & 75 & $8.1\times10^{-3}$ & 5 & 84 & 28 & 1.9 & $-369.42\pm0.06$ & $-374.75\pm0.07$ & $0.0446$ \\
        Tucker (equal cost) & 150 & $3.9\times10^{-3}$ & 19 & 23 & 55 & 1.7 & $-373.77\pm0.06$ & $-379.20\pm0.07$ & $0.0412$ \\
        \midrule
        MCP & 64 & {$7.1\times10^{-4}$} & 4 & 61 & 12 & 2.2 & {$-374.30\pm0.06$} & {$-379.67\pm0.06$} & {$0.0412$} \\
        \bottomrule
    \end{tabular}
\end{table*}

\section{Discussion}
\label{sec:discussion}

The representation used in this work compresses only the two lattice-vector dimensions of the tensor and keeps the orbital and displacement dimensions at full rank. This choice is supported by the alternative factorizations that we tested (Fig.~S1 of the Supplemental Material~\cite{SM}). Truncating the orbital and displacement dimensions is not viable for Si: retaining two of the four bands and three of the six displacement components leaves an error of about 57\% irrespective of the spatial rank, which shows that the vertex has no low-rank structure along these small dimensions. Merging the orbital and displacement indices into the lattice-vector dimensions, either in a single SVD of the whole tensor, as in the global SVD of Ref.~\cite{luo2024data}, or in a Tucker decomposition, requires more data than the corresponding scheme with separate indices at the same error. The price of this choice is that the core tensor retains all the $M$ combinations of orbitals and displacements: its size, $M r_{\rm t}^2$, and the cost of its contraction grow with the number of bands, and become the limiting factor for large manifolds.

This is the regime addressed by the MCP representation of Ref.~\cite{luo2026},
 and the two approaches differ in what they compress and in how the factors are obtained. MCP assigns band, mode, and momentum indices to the same factors, which removes the quadratic scaling of the memory with the number of bands and gives a cost of $\mathcal{O}(R)$ operations per matrix element; it is covariant under momentum-dependent gauge transformations, so that it can be applied directly in the Bloch gauge, and its factors are obtained by a weighted nonlinear fit on the coarse grid. The Tucker representation shares the lattice-vector bases among all orbitals and displacements; it is invariant under constant rotations of orbitals and displacements but, like the SVD, relies on the smoothness of the Wannier gauge.

\begin{figure*}[t]
    \centering
    \includegraphics[width=\textwidth]{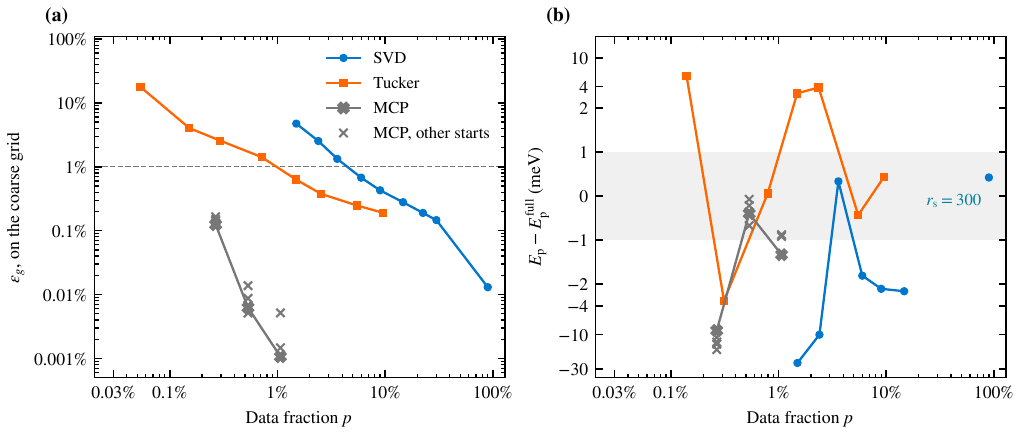}
    \caption{{Comparison of slice-wise SVD, Tucker and MCP for the short-range vertex of LiF. The data fraction $p$ counts the complex numbers stored relative to the full Wannier tensor. (a) Squared relative reconstruction error on the $8^3$ coarse grid, summed over all orbital pairs, phonon branches and momenta with $\mathbf{q}\ne0$. The dashed line marks 1\%. (b) Deviation of the polaron energy from the full-tensor result at $n=12$. The shaded band marks $\pm1$~meV. In both panels, large gray crosses identify at each number of terms $R$ the MCP fit with the smallest error of the contracted vertex on a $12^3$ grid, which does not enter the fit, and small gray crosses show the other random starts. {The selection is independent of the polaron energy. Lines are guides to the eye.} The vertical axis of (b) is linear between $-2$ and $2$~meV and logarithmic outside.}}
    \label{fig:lif_mcp}
\end{figure*}

The data fractions of the two works cannot be compared directly, since the coarse grids, the basis in which the error is evaluated, and the normalization of $p$ differ. Taking the SVD of the same tensor as a common reference, Ref.~\cite{luo2026} reports for Si a reconstruction error of 1\% with less than 0.2\% of the data, against about 3\% for the SVD, a gain of more than one order of magnitude, whereas the Tucker representation gains a factor of four to six over the SVD for errors between $10^{-3}$ and $10^{-2}$ (Table~\ref{tab:optimal_error_performances} and {Table~S4}). MCP is therefore the more compact representation, and its advantage is expected to grow with the number of bands.

{For LiF we fitted our own implementation of the MCP form to the same short-range tensor, starting from random factors and without a constraint on the acoustic phonons; a small penalty suppresses terms that cancel each other, the reference fit at each number of terms $R$ is selected on a $12^3$ grid that does not enter the fit, and better minima cannot be excluded (Supplemental Material~\cite{SM}). All three reconstructions are evaluated in the norm of this fit on the $8^3$ momentum grid, which differs from the Wannier-space norm used above.} Our fits confirm the compactness of MCP [Fig.~\ref{fig:lif_mcp}(a)]: with $R=16$ terms, 0.27\% of the data, the reconstruction error is 0.12\%, whereas it is still 0.19\% for Tucker with 9.6\% of the data and 0.15\% for the SVD with 30\%. The reconstruction error, however, does not predict the accuracy of the polaron energy equally well for the three representations [Fig.~\ref{fig:lif_mcp}(b)]. At $n=12$ the five fits with $R=16$ deviate from the full-tensor result by $-8.8$ to $-16.3$~meV, against $+3.2$ and $-1.8$~meV for Tucker ($r_{\rm t}=75$) and the SVD ($r_{\rm s}=20$), whose error in this norm, about 0.65\%, is five times larger. With $R=32$ (0.53\% of the data) all five fits lie within 1~meV, the selected one at $-0.39$~meV, but more terms do not improve the energy further: the selected $R=64$ fit deviates by $-1.33$~meV, although its reconstruction error is six times smaller than for $R=32$.

On the production grid, $n=120$, the selected $R=64$ fit deviates by $-1.80\pm0.09$~meV, close to the $-1.33$~meV of Tucker at $r_{\rm t}=150$. Evaluated on demand, it increases the sampling rate by a factor of 61 over the estimate for the full tensor, between the gains of Tucker at equal error (84) and at equal cost (23) [Fig.~\ref{fig:diagmc}(b) and Table~\ref{tab:diagmc}]. In our implementation MCP thus reaches an accuracy of 1 to 2~meV with about one fifth of the data of Tucker ($1.1\%$ against $5.5\%$) and at a comparable on-demand cost, but its error on the coarse grid does not indicate which accuracy is reached, and the outcome depends on the starting point and on the regularization of the fit (Supplemental Material~\cite{SM}).

On the other hand, the Tucker factors follow from a short sequence of SVDs, with an exactly known error and no adjustable parameters, are improved systematically by increasing the rank, and replace the Wannier-space vertex in existing codes, so that matrix elements at arbitrary momenta are obtained by standard Wannier interpolation. {The DiagMC results presented here are, in addition, compared with those of the uncompressed vertex.} We therefore regard the two representations as complementary: MCP where memory and cost per matrix element are critical and the number of bands is large, Tucker where a controlled, parameter-free compression is to be added to an established Wannier-interpolation workflow.

{A further practical consequence of the Tucker representation is that the cost of the interpolation at fixed rank depends only weakly on the size of the coarse grid at the ranks of interest: for Si at $r_{\rm t}=100$ it increases by 24\% from the $6^3$ to the $11^3$ grid, against a factor of about 5 for the SVD at fixed rank. As long as the rank required for a given error does not grow with the grid, the coarse grid can therefore be chosen according to the convergence of the vertex and to the cost of the first-principles calculation, rather than to that of the interpolation. As we showed here, the gain obtained in practice is also sensitive to the configuration: for Si, the speed-ups measured on a single thread follow the operation counts, whereas with 64 threads they are lower, and more so for Tucker than for the SVD. The values reported here thus represent a realistic case, and the ranks and the settings of the interpolation can be further optimized for a given application.}

\section{Conclusions}
\label{sec:conclusions}

We have introduced a compressed representation of the electron--phonon vertex in the Wannier basis based on the Tucker decomposition, in which all orbital and displacement components share a single pair of real-space bases and are coupled through a small dense core tensor. The factorization is computed by higher-order orthogonal iteration, without adjustable parameters other than the ranks and with an exactly known reconstruction error, and it replaces the Wannier-space vertex in existing workflows without changes to the interpolation or to the calculation of observables. For silicon, lead and magnesium diboride, at fixed reconstruction error the Tucker format requires 2--7 times less memory and interpolates 1.6--3.6 times faster than the slice-wise SVD for momenta evaluated on demand, and at equal cost it yields equal or better accuracy for the hole mobility, for the superconducting gaps and for the other superconducting properties. At the ranks of interest, its interpolation cost at fixed rank depends moreover only weakly on the size of the coarse grid, which makes larger and better converged grids accessible. In a diagrammatic Monte Carlo calculation of the electron polaron in LiF, Tucker at rank 75 reproduces the polaron energy of the full tensor within 1\%. Its factors occupy 1.5\% of the storage of the short-range tensor, and on-demand sampling takes about 1\% of the estimated time per step for the full tensor. When the Fourier sums are stored on the momentum grid, its tables are more than six times smaller than those of the SVD.

Taken together, the three representations compared in this work serve different needs. The slice-wise SVD remains a robust baseline, and at equal reconstruction error it is the more accurate one for the hole mobility of silicon, consistent with the different real-space distribution of the truncation error of the two decompositions. The Tucker representation is the natural choice when a controlled, parameter-free compression is to be added to an existing Wannier-interpolation workflow: it is more compact and faster than the SVD at equal error, and more accurate at equal measured cost. The momentum-conserving form of Ref.~\cite{luo2026}, in our implementation for LiF, is the most compact of the three and comparably fast on demand, at the price of a nonlinear fit whose outcome depends on the starting point and whose reconstruction error {on the coarse grid} is not a reliable indicator of the accuracy of the observable.

The treatment of the orbital and displacement dimensions in systems with many bands, a constraint on long-wavelength acoustic phonons, and the combination of the present real-space factorization with approaches that factorize band, mode, and momentum indices together~\cite{luo2026} are natural directions for future work.

\begin{acknowledgments}
This research was supported by the Austrian Science Fund (FWF) project 10.55776/PIN5456724. The computational results presented have been achieved using the Austrian Scientific Computing (ASC). D.P. received financial support from a Vienna
Doctoral School of Physics fellowship. 
\end{acknowledgments}

\section*{Data availability}
The data required to reproduce the results of this article will be made openly available in a public repository upon publication. The diagrammatic Monte Carlo code used in this work will be released publicly as open-source software.

\bibliography{references}

\end{document}